\documentclass[lettersize,journal]{IEEEtran}
\usepackage{amsmath,amsfonts}
\usepackage{amsmath}
\usepackage{bm}
\usepackage{amsthm}
\usepackage{amssymb}
\usepackage{algorithm}
\usepackage{algorithmic}
\usepackage{array}
\usepackage{textcomp}
\usepackage{stfloats}
\usepackage{url}
\usepackage{verbatim}
\usepackage{graphicx}
\usepackage{cite}
\usepackage{color}
\usepackage[caption=false,font=footnotesize]{subfig}
\usepackage{enumitem}
\usepackage{hyperref}
\hypersetup{colorlinks=false,linkcolor=blue,citecolor=green}
\usepackage{multirow} 
\usepackage{multicol} 
\usepackage{tabularx}
\usepackage{booktabs}
\usepackage{arydshln}  
\usepackage{authblk}

\allowdisplaybreaks[4]

\newtheorem{lemma}{Lemma}

\begin{document}

\title{WOS+: Wait-for-Optimal-Set for Wireless Federated Learning}

\author{Fangtong Zhou,~\IEEEmembership{Graduate Student Member, IEEE}, 
Yi Shi,~\IEEEmembership{Fellow, IEEE}, 
Yubo Wu,~\IEEEmembership{Member, IEEE}, 
Shiva~Acharya,~\IEEEmembership{Graduate Student Member, IEEE}, 
Luiz DaSilva,~\IEEEmembership{Fellow, IEEE},
Sastry Kompella,~\IEEEmembership{Fellow, IEEE},
Wenjing~Lou,~\IEEEmembership{Fellow, IEEE}, and Y.~Thomas~Hou,~\IEEEmembership{Fellow, IEEE}
\thanks{
Received 22 December 2025; revised 29 May 2026 and 25 September 2026;
accepted 13 Octoboer 2026.
This research was supported in part by 
ONR grant N00014-24-1-2730, 
NSF grants ECCS-2434000 and CNS-2312447, 
and Virginia Commonwealth Cyber Initiative (CCI).
This work was presented in part at the IEEE Military Communications Conference, Los Angeles, CA, USA, Oct. 2025 \cite{zhou2025wos}. (\emph{Corresponding author: Y.T.~Hou.)}}
\thanks{\copyright~2026 IEEE. Personal use of this
material is permitted. Permission from IEEE must
be obtained for all other uses, in any current or
future media, including reprinting/republishing
this material for advertising or promotional
purposes, creating new collective works, for
resale or redistribution to servers or lists,
or reuse of any copyrighted component of this
work in other works.}
\thanks{This is the author accepted manuscript of F. Zhou, Y. Shi, Y. Wu, S. Acharya, L. DaSilva, S. Kompella, W. Lou, and Y.T. Hou, ``WOS+: Wait-for-Optimal-Set for Wireless Federated Learning,''
\emph{IEEE Journal on Selected Areas in Communications}, vol.~44, pp.~6201--6217, 2026.
The final published version is available at \href{https://doi.org/10.1109/JSAC.2026.3745308}{10.1109/JSAC.2026.3745308}.}
\thanks{F. Zhou, Y. Wu, S. Acharya, and Y. T. Hou are with the Bradley Department of Electrical and Computer Engineering, Virginia Tech, Blacksburg, VA 24061 USA (e-mail: \{fangtongz, wuyubo, acharyashiva, thou\}@vt.edu).
Y. Shi, and L. DaSilva are with Commonwealth Cyber Initiative, Virginia Tech, Arlington, VA 22203 USA (email: \{yshi, ldasilva\}@vt.edu).
S. Kompella is with Nexcepta Inc., Gaithersburg, MD 20878 USA (email: sk@ieee.org).
W. Lou is with the Department of Computer Science, Virginia Tech, Arlington, VA 22203 USA (e-mail: wjlou@vt.edu).}
}

\IEEEaftertitletext{\vspace{-1.5\baselineskip}}

\maketitle

\begin{abstract}
The growing need for privacy-preserving machine learning has catalyzed research into federated learning (FL). 
Established FL client-selection schemes exhibit distinct limitations: ``Wait-for-all'' suffers from straggler effects due to heterogeneous client computation times, while ``Wait-for-one" converges slowly because clients contribute highly diverse and outdated model versions.
``Wait-for-$K$" combines the two schemes by allowing the central server to select $K$ clients in each round, while the remaining clients continue local training. 
However, this approach may not work well in practice since determining an appropriate value of $K$---whether fixed or dynamically adjusted---is fundamentally difficult due to the tight coupling between the effective round duration, wireless channel conditions, and scheduling policy.
Therefore, instead of fixating on finding a value $K$, 
this paper proposes a novel client selection and aggregation strategy called \emph{Wait-for-Optimal-Set (WOS+)} that dynamically determines the cut-off time that selects an optimal subset of clients to participate in each round.
WOS+ further integrates a joint resource-block (RB) allocation, modulation-and-coding-scheme (MCS) selection, and power-allocation algorithm to enable immediate uplink transmission upon completing local training at a client. 
Through extensive simulations in a UAV-based FL scenario, WOS+ demonstrates superior convergence speed and model accuracy compared to existing methods, especially under time-varying channels and heterogeneous device capabilities.
\end{abstract}


\section{Introduction}\label{sec:introduction}
With the growing concerns over data privacy, conventional centralized machine learning (ML) that relies on aggregating raw data to a central server has become inadequate. 
This has motivated the development of federated learning (FL)~\cite{dinh2020federated, li2020:spm:fl_survey, chen2022federated}, a decentralized ML paradigm that enables multiple clients (e.g., mobile devices or edge nodes) to collaboratively train a global model without sharing their private local data.
FL inherently addresses privacy preservation and legal constraints by keeping data on-device and only exchanging models for updates. 
It also reduces communication overhead by not transmitting raw data. 
FL has found broad applications in areas such as smart healthcare~\cite{li2021federated} (e.g., cross-institutional medical imaging), intelligent transportation systems~\cite{li2021privacy} (e.g., real-time traffic prediction using data from distributed vehicles), mobile device personalization~\cite{sakhnovych2023comparison} (e.g., next-word prediction and keyboard auto-correction), satellite networks~\cite{zhou:2024:iccw:decentralized_satellite} (e.g., remote sensing image classification and earth observation), 
and distributed foundation model training~\cite{du:2024:wc:foundation} (e.g., multi-modal learning across wireless edge devices).

Despite its advantages and potential, deploying FL in wireless networks faces some critical challenges.
First, the frequent uplink/downlink exchanges for uploading local updates and broadcasting the global model can incur substantial latency under limited bandwidth.
Second, wireless channels are time-varying and unpredictable, bringing additional complexity to client selection and making data communication fluctuate in rate, latency, and reliability.
Additionally, the intrinsic heterogeneity in wireless clients' computational capability still remains, leading to varying local training times across clients.

There are some well-known aggregation schemes that have been proposed for FL.
In the so-called ``wait-for-all” scheme (also known as synchronous aggregation scheme)~ \cite{mcmahan2017communication, wang2019adaptive, yang2020energy, li2020federated, liu2023sparse, sami2022over, lang2024stragglers, chen2020joint, amiri2020federated, yang2019scheduling, singh2024communication, zhou2024over, zhou2023over, liu2020client}, the central server aggregates local models in each round only after receiving updates from all clients and then broadcasts the updated global model to them. 
Specifically, every client starts its local training from the \emph{same} global model, ensuring that data from all clients contributes equally to the model update in every round.
This is particularly advantageous in scenarios with high data heterogeneity~\cite{li2020federated}.
However, due to disparities in computation times and channel conditions among client devices, synchronous aggregation is inherently susceptible to the straggler effect.
In this setting, the duration of each round is dictated by the slowest client, whether limited by processing capability, poor channel quality, or low transmission power.
In the extreme case, this bottleneck can severely degrade the overall speed of model aggregation \cite{lang2024stragglers}.

To address the straggler effect, authors in \cite{xie2020zeno++, wang2022asynchronous, chen2020asynchronous, yu2023async, liu2024aedfl, zhou2026:wiopt:fedhusky} propose the so-called ``wait-for-one" scheme (also known as asynchronous aggregation scheme), in which the central server updates the global model as soon as it receives a new local model from any client and broadcasts the updated global model immediately. 
In this scheme, although the straggler effect is completely eliminated, the scheme introduces a new problem---the model versions among the clients will exhibit wide disparity over time (instead of being synchronous as in wait-for-all), resulting in slow convergence.

To balance (and generalize) wait-for-all and wait-for-one schemes, the ``wait-for-$K$" scheme was proposed \cite{zhang2021csafl, ma2021:jsac:fedsa, chai2020fedat}. 
Instead of waiting for all clients or just any one client, this scheme waits for exactly $K$ clients' local models to perform the aggregation.
Based on the vanilla ``wait-for-$K$" scheme, some additional extensions can be made. 
For example, in \cite{wu2020safa}, the server selects up to $K$ of the clients that finish within a fixed time interval using a fairness-aware priority rule that favors clients underrepresented in previous rounds.
Similarly, in \cite{zhou2022time}, the server prioritizes the top-$K$ clients with the strongest channel conditions. 
While these wait-for-$K$ methods differ in how the $K$ participating clients are chosen, they all suffer from the same inherent limitations: (i) the value of $K$ is fixed in all aggregation rounds;
and (ii) there is no systematic approach to set the length of the time interval for aggregation as well as the value of $K$.

To address these limitations in wait-for-$K$, 
the so-called ``adaptive-$K$" scheme has been proposed \cite{hu2023scheduling, liu2021adaptive, sun2024:tmc:staleness, chen2025adaptive}, where 
$K$ can be set to different values in each round. 
Specifically, in \cite{hu2023scheduling}, the server periodically aggregates updates from a subset of ready devices to reduce the straggler effect without incurring excessive model exchanges.
It further designs a scheduling policy that jointly considers wireless channel quality and training-data representation to mitigate update staleness.
However, its aggregation is still triggered by a fixed period and requires a pre-defined maximum number of scheduled devices, which may not adapt well to dynamic client completion times and wireless conditions.
\cite{liu2021adaptive} leverages deep reinforcement learning to select the value $K$.
Since it heavily relies on knowledge of future client completion times and time-varying channel conditions, both of which are difficult to obtain in practice, the feasibility of its deployment is in question.
\cite{sun2024:tmc:staleness} and \cite{chen2025adaptive} both adopt Lyapunov optimization to choose how many clients to aggregate in each round based either on long-term staleness~\cite{sun2024:tmc:staleness} or latency~\cite{chen2025adaptive} thresholds. 
However, because they optimize long-term performance rather than per-round update quality, 
stale local models may still be aggregated in some rounds, 
degrading the global update and ultimately lowering convergence accuracy.
Further, these works~\cite{hu2023scheduling, liu2021adaptive,sun2024:tmc:staleness, chen2025adaptive} mainly focused on client-side computation and either ignore communication issues \cite{liu2021adaptive, sun2024:tmc:staleness}, or approximate them with overly simplified models \cite{hu2023scheduling, chen2025adaptive}.

 
Although adaptive-$K$ is more flexible than using a fixed $K$, determining an appropriate value of $K$ in practice remains fundamentally difficult.
The goal of this paper is to shift the design paradigm 
from {\em number-based\/} (i.e., 
determining how many clients to wait for) to 
{\em time-based\/}
(i.e., dynamically determining when to stop waiting), and address the resulting computation and communication challenges.
Specifically, 
(1) from computation perspective, the challenge is to determine a cut-off time and the corresponding aggregation set for each round, ensuring no highly stale local models are included in the aggregation;
(2) from communication perspective, the challenge is to incorporate wireless transmission (including radio resource allocation, modulation and coding, and power control) at each client into the process of optimizing model aggregation.
To address these challenges, we present a novel FL scheme,
termed \textit{Wait-for-Optimal-Set} (WOS+\footnote{A ``+" sign here indicates improvement over WOS in \cite{zhou2025wos}.}). 
WOS+ bypasses the conventional step of determining the value $K$ in client selection and instead sets an optimal cut-off time in each round for the set of local models for aggregation.
Further, to reduce transmission latency and to improve training efficiency, 
WOS+ explicitly optimizes resource allocation for wireless transmissions among the clients.
The main contributions of this paper are:

\begin{itemize} 

\item For training (computation), WOS+ introduces two mechanisms.
First, WOS+ dynamically determines the cut-off time and aggregation set in each round based on a model-version gap threshold, clients' model-version gaps, and clients' completion times.
The cut-off time is chosen such that: 
(i) clients selected by the cut-off time will have a model-version gap no greater than a pre-defined threshold; 
(ii) clients not selected by the cut-off time will still be selected in some future rounds before their model-version gaps exceed the threshold.
This mechanism bypasses specifying $K$, and thus 
does not require any knowledge of future client completion times. 
It prevents overly stale updates from contaminating the global model while avoiding wasting precious time for clients who are not in urgent for aggregation.

\item 
Second, we investigate how the model-version gap threshold affects global model accuracy at different training stages and find that a large threshold becomes increasingly harmful in later rounds.
Based on this finding, we propose WOS+ employs a stage-adaptive threshold instead of a constant one.  
That is, WOS+ uses a large threshold in early training (to allow shorter cut-off time and more rounds for faster convergence) and then gradually decreases (tightens) the threshold as training proceeds.


\item 
From wireless communications perspective,
WOS+ explicitly incorporates and optimizes wireless transmissions among the clients, 
such as resource block (RB) allocation, modulation and coding scheme (MCS) selection, and power control.  
This component (on wireless communications) reduces per-round communication latency under time-varying, frequency-selective channels, which in turn improves model aggregation and training efficiency.
In contrast, most existing FL approaches either neglect key radio resource allocation constraints or rely on simplified communication assumptions (e.g., static channels, fixed-rate links, or RB-agnostic scheduling), limiting their applicability to real-world wireless systems.

\item 
Through extensive simulation experiments, 
we demonstrate that WOS+ consistently outperforms state-of-the-art algorithms in terms of test accuracy, with up to 
$20$\%, $25$\%, and $35$\% improvement in 
accuracy on MNIST, Fashion-MNIST, and CIFAR-10 datasets, respectively.
Furthermore, we show that WOS+'s performance is robust to varying bandwidth, number of clients, and initial model-version gap thresholds.
Also, WOS+'s adaptive setting of the per-round model-version gap threshold outperforms both fixed and increasing model-version gap threshold approaches.

\end{itemize}

The remainder of this paper is organized as follows. 
In Section~\ref{sec:system model}, we present a system model for semi-asynchronous FL.
Section~\ref{sec:example} presents the design of cut-off time in WOS+
and Section~\ref{sec:wireless} presents the optimization of wireless transmission in WOS+.
In Section~\ref{sec:results}, we present 
simulation results. 
Section~\ref{sec:conclusion} concludes this paper.

\section{System Model}\label{sec:system model}

\begin{table}[t]
    \centering
    \caption{Notation}
    \label{tab:notation}
    \renewcommand{\arraystretch}{1.15}
    \begin{tabularx}{\linewidth}{@{}l X@{}}
        \toprule
        \textbf{Symbol} & \textbf{Definition} \\
        \midrule
        $B$ & Bandwidth for each RB \\
        $\mathcal{B}_i$ & Mini-batch dataset randomly sampled from $\mathcal{C}_i$ \\
        $b_i$ & Data sample from $\mathcal{B}_i$ \\
        $\beta_i^t$ & Aggregation weight of client $i$ in round~$t$ \\
        $\mathcal{C}_i$ & Dataset of client $i$ \\
        $D_{i}^{s(i)}$ & Computation latency of client $i$ to perform the local training of the global model received in round $s(i)$ \\
        $\Delta_{\rm cutoff}^t$ & Cut-off time in round $t$ \\
        $\Delta_{\rm round}^t$ & Duration of round $t$ \\
        $\Delta_{\rm frame}$ & Duration of a frame \\
        $d_i^{s(i)}$ & Computation latency of client $i$ to complete a single local iteration when it receives the global model in round $s(i)$ \\
        $\delta^{t,s(i)}$ & Model-version gap of client $i$ between round $s(i)$ and round $t$\\
        $\eta$ & Step size of gradient descent \\
        $[\Gamma_\ell,\Gamma_{\ell+1})$ & Range of SNR in MCS level $\ell$ \\
        $\bm{g}_i^t$ & Accumulated local gradient of client $i$ in round $t$\\
        $H$ & Number of local iterations \\
        $\bm{H}_{i,j}^t(\tau)$ & Channel gain for client $i$ on RB $j$ in frame $\tau$ from round $t$ \\
        $\kappa$ & Constant regarding weighted aggregation \\
        $M$ & Number of RBs \\
        $m^t_{i,j}(\tau)$ & Highest MCS level selected by client $i$ using RB $j$ in round $t$'s frame $\tau$ \\
        $N$ & Number of clients \\
        $N_0$ & Noise spectral density \\
        $p_{i,j}^t(\tau)$ & Transmit power of client~$i$ on RB~$j$ in round~$t$'s frame~$\tau$ \\
        $Q_i$ & Model size of client $i$ \\
        $R_{i,j}^t(\tau)$ & Achievable data rate for client $i$ on RB $j$ in round $t$'s frame~$\tau$ \\
        $R_{i,j,\ell}^t(\tau)$ & Data rate of client $i$ on RB $j$ and MCS level $\ell$ in round~$t$'s frame~$\tau$ \\
        $R^{\ell}$ & Data rate of MCS level $\ell$ \\
        $s(i)$ & Model version that client $i$ uses as the starting point for local training \\
        $\mathcal{S}^t$ & Set of clients selected at $t$-th round \\
        $\sigma_{i,j}^t(\tau)$ & Effective channel gain of client $i$ using RB $j$ in round $t$'s frame~$\tau$ \\ 
        $T$ & Number of communication rounds \\
        $\Theta^{0}$ & Initial threshold of model-version gap \\
        $\varphi$ & Threshold tuning parameter \\
        $\bm{w}^t$ & Global model at $t$-th round \\
        $\bm{w}_i^t$ & Local model of client $i$ at $t$-th round \\
        $\bm{w}_i^{t,h}$ & Local model of client~$i$ in $t$-th round and $h$-th local iteration \\
        $x_{i,j}^t(\tau)$ & RB allocation for client~$i$ of RB~$j$ in round~$t$'s frame~$\tau$ \\
        $y_{i,\ell}^t(\tau)$ & MCS level assignment by client~$i$ of level~$\ell$  in round~$t$'s frame~$\tau$\\
        \bottomrule
    \end{tabularx}
\end{table}

\begin{figure}[t]
	\centering
	\includegraphics[width=0.48\textwidth]{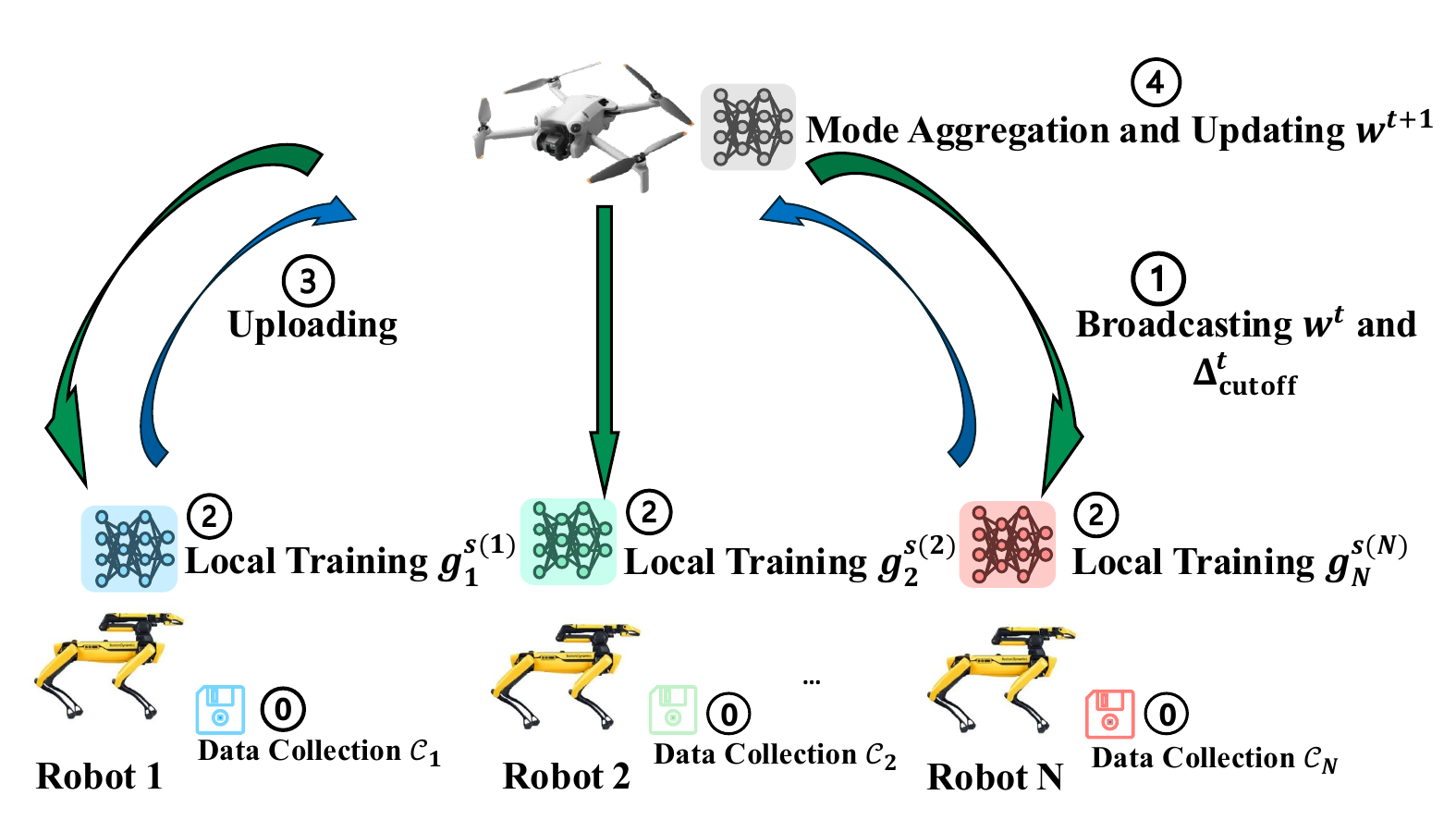}
    \vspace{-0.5cm}
	\caption{System model for semi-asynchronous FL in an autonomous team.}
	\label{fig-system model}
    \vspace{-0.5cm}
\end{figure}

We study FL in a wireless environment.  
Table~\ref{tab:notation} lists all symbols in this paper. 
We consider a 
set of $\mathcal N$ 
autonomous systems (robots, serving as clients in FL) randomly deployed on the ground over an area and a UAV (server) in the air (see Fig.~\ref{fig-system model}). 
An application of such a deployment can be found in a post-disaster scenario, where 
a team of robots is deployed first in the area (e.g., for surveying) before humans are sent.

We assume each robot is equipped to collect
visual and sensory data of the environment and can train image recognition models locally 
(e.g., to identify objects of interest). 
Under FL, rather than transmitting raw data to the UAV server, each robot only uploads its locally trained model to the UAV, which then aggregates and updates 
the global model and broadcasts the new global model to all clients.

\noindent {\bf Workflow\/} \ \ \ 
The workflow of a training round 
in our semi-asynchronous FL is as follows. 
\begin{enumerate}[start=0]
    \item Each robot $i \in {\mathcal N}$ collects its local dataset $\mathcal{C}_i$ continuously.
This process is independent of training rounds and any of the following steps.  
    
    \item At the beginning of the $t$-th training round, each robot $i$ receives the global model $\bm{w}^t$ from the UAV server (via wireless broadcast), along with a cut-off finish time of this round, denoted as  $\Delta_{\rm cutoff}^t$ (which will be detailed in Section~\ref{sec:example}).
If robot $i$ is still busy with training of a previous round, it ignores and discards this new global model. Otherwise, robot $i$ sets the initial local model for this round $\bm{w}_i^{t,0}$ to: 
    \begin{align}
        \bm{w}_i^{t,0}=\bm{w}^t.
    \end{align}
    
    \item After initializing $\bm{w}_i^{t,0}$, this robot $i$ performs $H$ rounds of mini-batch stochastic gradient descent (SGD) as follows:\footnote{All robots run the same number of iterations $H$ to ensure fairness.}
    \begin{align}
        \bm{w}^{t,h+1}_i = \bm{w}^{t,h}_i - \eta \tilde \nabla f_i(\bm{w}^{t,h}_i) \ \ (h=0,1,\ldots, H-1),
    \end{align}
    where $\eta$ is the learning rate, $h$ is the index of local iteration, and $f_i(\cdot)$ is robot $i$'s loss function.
    $f_i(\cdot)$ can be expressed as: 
    \begin{align}
        f_i(\bm{w}^{t,h}_i)=\frac{1}{|\mathcal{B}_i^{t,h}|}\sum_{b_i\in\mathcal{B}_i^{t,h}}\ell(\bm{w}^{t,h}_i,b_i),
    \end{align}
    where $\mathcal{B}_i^{t,h}$ denotes the $h$-th mini-batch of 
    samples randomly selected from the dataset $\mathcal{C}_i$. 
    After completing $H$ local iterations, robot $i$ computes its accumulated stochastic local gradient $\bm{g}_i^t$ as:
    \begin{align}\label{eq:accumulated gradients}
        \bm{g}_i^{t} = \sum_{h=0}^{H-1} \tilde \nabla f_i(\bm{w}_i^{t,h}) = -\frac{1}{\eta} (\bm{w}_i^{t,H} - \bm{w}_i^{t,0}).
    \end{align}
    \item 
    If robot $i$ completes its computation 
    before this round's cut-off time $\Delta_{\rm cutoff}^t$,
    it uploads $\bm{g}_i^{s(i)}$ 
    (where $s(i)$ denotes the most recent round in which robot $i$ received the global model and began local training, with $s(i)\leq t$) to the UAV server; otherwise, it continues its local training.
    All clients that finish their $H$ iterations of local training 
    before $\Delta_{\rm cutoff}^{t}$ in round $t$
    form the set $\mathcal{S}^t$ (a subset of $\mathcal{N}$).

    \item 
    Upon receiving the local gradients $\bm{g}_i^{s(i)}$ from each robot~$i$ in the subset $\mathcal{S}^t$, the UAV server aggregates them and updates the global model $\bm{w}^{t+1}$ as follows:
    \begin{align}\label{eq-global model updating}
        \bm{w}^{t+1} = \bm{w}^{t} - \frac{\eta}{|\mathcal{S}^t|} \sum_{i \in \mathcal{S}^t} \bm{g}_i^{s(i)}.
    \end{align}
    Then we enter step 1 for the next round, i.e.,     
    the updated global model $\bm{w}^{t+1}$ is broadcast to all robots. 
    
\end{enumerate}
The above process for a training round continues until the time constraint is reached. 

\begin{figure}[t]
	\centering
	\includegraphics[width=0.3\textwidth]{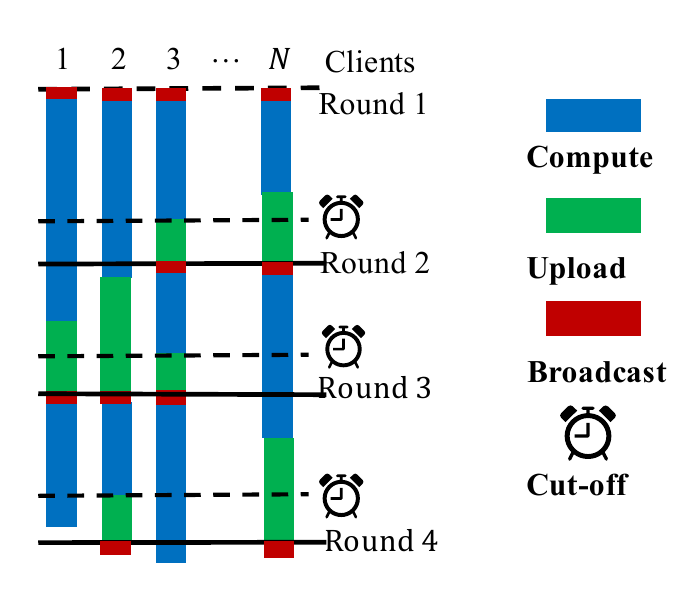}
    \vspace{-0.5cm}
	\caption{Illustration of per-round computation time for each client in semi-asynchronous FL.}
	\label{fig-wos}
    \vspace{-0.6cm}
\end{figure}

\noindent {\bf Model-Version Gap\/} \ \ \ 
As described in step 3 of the workflow, clients not completed their local training 
before $\Delta_{\rm cutoff}^t$ in round $t$
will continue their local training and upload their $\bm{g}_i^{s(i)}$ upon completion in a future round (see Fig.~\ref{fig-wos}). 
As a result, in 
the $t$-th round,
clients in $\mathcal{S}^t$ may upload their updates that are computed with different versions of the global model.
The mismatch between model version $s(i)$ ($i \in \mathcal{S}^t$) and $t$ is referred to as the \emph{model-version gap}\footnote{Our term of ``model-version gap" is identical to the term ``age of local update'' (ALU) in ~\cite{hu:2021:scheduling:spawc, hu2023scheduling}. We purposefully chose to use the word ``version" rather than ``age" in the term to emphasize an integer-valued, index-based definition.} $\delta^{t,s(i)}$, i.e.:
\begin{align}\label{mvg}
    \delta^{t,s(i)} = t - s(i),\quad (i\in \mathcal{S}^t).
\end{align}
A smaller value of $\delta^{t,s(i)}$ indicates a fresher model used by client $i$ in its training, while a larger value implies greater staleness.

\noindent {\bf Aggregation based on Model-Version Gap\/} \ \ \ 
Since clients upload updates trained on different versions of the global model,
directly averaging such heterogeneous updates as in \eqref{eq-global model updating} in step~4 can degrade convergence.
Accordingly, model aggregation should be performed based on model-version gap, assigning higher weight to updates trained on more recent models (i.e., smaller $\delta^{t,s(i)}$). 
Such staleness-aware reweighting has been widely adopted in asynchronous and semi-asynchronous FL to mitigate the adverse impact of mixing updates trained on different global-model versions \cite{wang2022asynchronous, chen2020asynchronous, yu2023async, liu2024aedfl}. 
Following this principle, the global aggregation in \eqref{eq-global model updating} is improved by integrating the model-version-gap-aware aggregation as
\begin{align}\label{eq:global update}
    \bm{w}^{t+1}=\bm{w}^{t} - \eta\sum_{i\in \mathcal{S}^t}\beta_i^t\bm{g}_i^{s(i)},
\end{align}
where $\beta_i^t$ denotes the aggregation weight for client $i$ in round~$t$.
The design of $\beta_i^t$ will be introduced in Section~\ref{sec:results}.

\noindent {\bf Per-Round and Per-Iteration Computation Time\/} \ \ \ 
Denote $D_i^j$ as the computation time for client $i$ to complete its $j$-th round of local training, 
and $d_i^{j}$ as the computation time to perform a single local iteration in this local training. 
The value of $d_i^{j}$ is mostly determined by hardware capability and the local dataset.
As a result, $d_i^{j}$ may vary significantly across different clients $i \in {\mathcal N}$.
Further $d_i^{j}$ may also vary in different round $j$ for the same client $i$ 
(see Fig.~\ref{fig-wos}).

But for a given round $j$, it is reasonable to assume that the per-iteration computation time $d_i^{j}$ 
remains approximately constant for all iterations $H$. 
This is because within a local training round $j$, 
(i) the device execution pipeline is fixed,
and (ii) the local dataset used in the round is not changed.
Hence, we have:
\begin{align}\label{eq-comp latency}
    D_i^{j} = Hd_{i}^{j}.
\end{align}
In practice, $d_i^j$ is measured locally by client $i$ using recent mini-batch training records.
The local client then reports this value to the UAV server.



\noindent {\bf Communication Delay\/} \ \ \ 
An accurate accounting of timing for each round must include time spent for communication---in both downlink (for global model dissemination) and uplink (for local model uploading).  

For downlink, the time spent on the broadcast of a global model is usually much smaller than the time required for a client to upload a local model. 
This is because: 
(i) downlink broadcast transmission typically occupies its own (dedicated) channel and is not shared with any client, 
(ii) the UAV's transmit power is substantially higher than that of a client,\footnote{In this work, the UAV is designed for military or disaster-response operations. 
Such UAVs carry tactical radio modules and can provide transmit powers on the order of several watts to tens of watts.}
and 
(iii) the size of the global model (in bytes) is the same as that of a local model.
We can bound the downlink broadcast time with a small constant, denoted as $\psi$.

For uplink, all $N$ clients share the same uplink channel and thus must be scheduled for transmission.
Here, the transmission delay for each client to upload its local model is much more complicated and involves resource allocation (scheduling) at a smaller time scale, which we elaborate as follows. 

\noindent {\bf Uplink Resource Allocation and Scheduling\/} \ \ \ 
Assume the uplink channel bandwidth consists of $M$ resource blocks (RBs).
In the time domain, RB resource allocation (scheduling) is performed for each time frame, with the size of a frame determined by channel coherence time.\footnote{A frame may consist of multiple smaller time slots, such as TTIs \cite{3gpp}.}

Denote $\mathcal{S}^t(\tau)$ as the set of clients that finished training before the $\tau$-th time frame in round $t$ but have not completed uploading by the beginning of frame.
Note that $\mathcal{S}^t(\tau)\subseteq \mathcal{S}^t$. 
Denote $x_{i,j}^t(\tau)$ as a binary variable indicating whether RB $j$ is allocated to  client $i$ in frame $\tau$ of round $t$, i.e.,
\begin{align*}
    x_{i,j}^t(\tau)=\left\{
\begin{aligned}
&1, & & \text{if RB}~j~\text{is allocated to client $i$ in frame $\tau$}\\
&&&\text{of round $t$}, \\
&0&  & \text{otherwise.} 
\end{aligned}
\right.
\end{align*}
Since an RB can only be assigned to one client for a frame $\tau$, we have:
\begin{align} \label{eq:cons:rb}
    \sum_{i \in\mathcal{S}^t(\tau)} x^t_{i,j}(\tau) \leq 1 \quad (j=1,2,\ldots, M).
\end{align}
Note that due to frequency-selective multipath fading, RB allocation is critical to optimize uplink throughput and reduce transmission latency.

To calculate data rates, we adopt the 5G-NR transmission model \cite{ETSI38214}, where data rates are set by $L$ discrete MCS levels.
Denote $y_{i,\ell}^t(\tau)$ as a binary variable indicating whether MCS level $\ell$ is assigned to client $i$ in frame $\tau$ of round $t$, i.e., 
\begin{align*}
    y_{i,\ell}^t(\tau)=\left\{
\begin{aligned}
&1, & & \text{if MCS level}~\ell~\text{is assigned to client $i$ in frame}\\
&&&\text{$\tau$ of round $t$}, \\
&0&  & \text{otherwise.} 
\end{aligned}
\right.
\end{align*}
Since a client can only work with one MCS level (which will apply to all RBs allocated to this client), we have: 
\begin{align}\label{eq:cons:mcs}
    \sum_{\ell=1}^L y_{i,\ell}^t(\tau)= 1 \quad (i \in\mathcal{S}^t(\tau)).
\end{align}

Denote $P_{\rm max}$ as the total transmit power limit for each client.
This total transmit power is shared across the RBs allocated to the client.
Denote $p_{i,j}^t(\tau)$ as the power allocated to RB $j$ at client $i$ in frame $\tau$ of round $t$.
Then we have:
\begin{align}\label{eq:cons:power constraint}
     0\leq \sum_{j=1}^Mp_{i,j}^t(\tau)\leq P^{\rm max} \quad (i \in\mathcal{S}^t(\tau)).
\end{align}

The scheduling decision on RB allocation $x_{i,j}^t(\tau)$, MCS assignment $y_{i,\ell}^t(\tau)$,
and power control $p_{i,j}^t(\tau)$ will determine the amount of data that client $i$ can upload in frame $\tau$.
The uplink transmission delay for a client is therefore determined by the scheduling decisions in each time frame involving the client in the round.  
We will show how to optimize this uplink transmission delay for each client in Section~\ref{sec:wireless}.

\section{WOS+: Design of Cut-off Time}\label{sec:example}
\subsection{Basic Idea}
Cut-off time design is challenging: an earlier cut-off (shorter duration) enables more rounds and thus faster convergence, whereas a later cut-off (longer duration) includes more clients per round, which can improve model accuracy.
WOS+ resolves this trade-off by defining the cut-off time through a model-version gap threshold: a round stops waiting once an allowable gap is met, and thus additional arrivals would contribute limited benefit. 
Moreover, WOS+ adapts this threshold over training to match the changing staleness–accuracy trade-off.

\subsection{Model-Version Gap Threshold}

WOS+ integrates the model-version gap into the cut-off time design via a \emph{model-version gap threshold} $\Theta^t$, which specifies the maximum staleness tolerated for an update to be admitted in round $t$.
Intuitively, $\Theta^t$ limits how far the global model used to initiate a client’s local training can lag behind the current global model when the client finishes and uploads.

This threshold directly shapes the cut-off time. 
A smaller (more stringent) $\Theta^t$ imposes a stronger freshness requirement; consequently, the server may need to wait longer for slow clients---especially those that started earlier---to finish within the allowed model-version gap, leading to a later cut-off time and longer round duration.
In contrast, a larger $\Theta^t$ relaxes the freshness requirement, allowing the server to cut off earlier without waiting for stragglers, resulting in shorter rounds but potentially admitting outdated updates.
In this way, $\Theta^t$ provides a simple knob to couple update freshness with round truncation.

Given the current round’s model-version-gap threshold $\Theta^t$, WOS+ determines the corresponding cut-off time for this round.
The rationale behind WOS+'s cut-off time design is to ensure that each client completes its local model update within at most $\Theta^t+1$ rounds from the current global model version. 

\subsection{Model-Version Gap Threshold: From Static to Adaptive}

Using a fixed model-version gap threshold $\Theta^t$ in every round is suboptimal: as training progresses, the staleness–accuracy trade-off changes, so one constant threshold cannot jointly maintain fast progress and limit the impact of stale updates.
Instead, the threshold must react to the evolving training conditions, such as fluctuations in client computation and communication latency and variations in staleness distribution. 
Designing such an adaptive model-version gap threshold is non-trivial because the server must dynamically trade off model freshness against system-level constraints in real time, all while preventing harmful stale updates and avoiding unnecessary delays. 
Consequently, selecting the model-version gap threshold $\Theta^t$ becomes a key factor that directly impacts both the stability and the overall convergence behavior of the system.

To address the above issues, we conduct a convergence analysis to demonstrate the relationship between the model-version gap threshold $\Theta^t$ we choose at each round and the current training progress. 
This analysis provides a theoretical insight into how the model-version gap evolves throughout training, which is essential for designing an adaptive model-version gap threshold and, consequently, for determining the cut-off time.

Our analysis needs four assumptions.

\emph{
Assumption~1: (Unbiased stochastic gradients with bounded variance)
For each client $i$ and each local iteration, the mini-batch stochastic gradient $\widetilde{\nabla} f_i(\bm{w})$ is an unbiased estimator of the full local gradient, and its variance is bounded by $\sigma^2$, i.e., 
\begin{align*} 
&\mathbb E[\tilde{\nabla} f_i(\bm{w})] = \nabla f_i(\bm{w}). \\
&\mathbb E\|\tilde{\nabla} f_i(\bm{w})-\nabla f_i(\bm{w})\|^2 \le \sigma^2. 
\end{align*} 
}
Assumption~1 is widely adopted in FL convergence analysis~\cite{fang:2022:tsp:ZeroOrder, wang:2020:nips:tackling, karimireddy:2020:icml:scaffold}.
Conditioned on the history before each local sampling step, the stochastic gradient is unbiased, and its noise has conditional second moment at most $\sigma^2$.
Mini-batch sampling uses independent random draws across clients and local iterations, and is independent of the clients' computation times and channel realizations, which determine the client selection in WOS+.

\emph{Assumption 2:
(Bounded model-version gap) Model-version gaps of client $i$ is bounded as
\begin{align*}
    0\leq \delta^{t,s(i)} \leq \Theta^{t}.
\end{align*}
}
Assumption 2 will be met by our algorithm.

\emph{Assumption 3:
(Smoothness and convexity) All loss functions $f_i(\cdot)$, $\forall\,i\in \mathcal{N}$, are $L$-smooth and $\mu$-strongly convex, i.e.,
\begin{align*}
    &\Vert\nabla f_i(x)-\nabla f_i(y)\Vert\leq L\Vert x-y\Vert\\
    &f_i(y)-f_i(x)\ge \nabla f_i(x)^T(y-x)+\frac{\mu}{2}\Vert x-y\Vert^2 .
\end{align*}
}
Assumption~3 is satisfied for basic machine learning models such as L2-SVM and linear regression. 
This assumption may or may not hold for deep neural networks due to the complex structures of their nonlinear activation functions.
In this paper, we assume it holds to obtain insight for our algorithm design.

\emph{
Assumption~4:
(Global gradient variance bound)
The local gradients have a bounded global variance, i.e.,
\begin{equation*}
    \|\nabla F(\bm{w})-\nabla f_i(\bm{w})\|^2
    \le
    \Gamma^2.
\end{equation*}
}
The constant $\Gamma^2$ quantifies the degree of data heterogeneity.

Before stating Lemma 1, we define the aggregated update in round $t$ as
$$
\bar{\bm{g}}^t
\triangleq
\sum_{i\in \mathcal{S}^t}\beta_i^t \bm{g}_i^{s(i)}
=
\sum_{i\in \mathcal{S}^t}\beta_i^t
\sum_{h=0}^{H-1}
\nabla\tilde f_i(\bm{w}_i^{s(i),h}),
$$
where $\beta_i^t\ge0$ and $\sum_{i\in\mathcal{S}^t}\beta_i^t=1$.
Thus, the global update in \eqref{eq:global update} reads $\bm w^{t+1}=\bm w^t-\eta\bar{\bm g}^t$.

\begin{lemma}\label{lemma:1}
Suppose Assumptions 1--4 hold, $\Theta^t\le\Theta^0$, and $0<\eta\le\frac{1}{4LH}$. 
Define $r_0=\mathbb E[F(\bm{w}^0)-F^*]$, $\rho=1-\frac{\mu\eta H}{2}$, $c=\frac{\eta}{2H}+2L\eta^2$, $\mathcal K=N(\Theta^0+1)$, $J=H(H-1)/2$, and $B_0=3H^2\Gamma^2+4L\eta\mathcal K H^2\sigma^2$, $A_t=3\mathcal K L^2\eta^2\left[H^4(\Theta^t)^2+J^2\right]$, $A_{\max}=3\mathcal K L^2\eta^2\left[H^4(\Theta^0)^2+J^2\right]$.
If the step size additionally satisfies $\chi\triangleq\frac{16LcA_{\max}}{1-\rho}<1$,
then, for every $T\ge1$,
\begin{align*}
    \mathbb E[F(\bm{w}^T)-F^*]
\le
\rho^T r_0+
c\sum_{t=0}^{T-1}\rho^{T-1-t}\Xi^t,
\end{align*}
where
$\Xi^t=B_0+A_t\mathcal M$ and 
\begin{align*}
    \mathcal M=\frac{16L\left(r_0+\dfrac{cB_0}{1-\rho}\right)+8\Gamma^2+2\sigma^2}{1-\chi}.
\end{align*}
The constant $\mathcal M$ is independent of the training horizon $T$.
\end{lemma}

The proof of Lemma~\ref{lemma:1} is given in the Appendix.
The key step bounds the second moments of the local stochastic gradients (and thus of \(\bar{\bm g}^t\)) using the optimality gap, subsequently closing this bound via the descent recursion. 
Consequently, \(\mathcal M\) and all other constants in Lemma~\ref{lemma:1} are independent of \(T\).
Moreover, since \(\frac{c}{1-\rho}=\frac{1+4L\eta H}{\mu H^2}\) and \(A_{\max}=\mathcal{O}(\eta^2)\), we have \(\chi=\mathcal{O}(\eta^2)\), ensuring the step-size condition holds for any sufficiently small \(\eta\).

If $\Theta^t$ is nonincreasing and integer-valued (as in \eqref{eq:R tuning}), there exists $t_0$ such that $\Theta^t=\Theta^\infty\triangleq\lim_{t\to\infty}\Theta^t$ for all $t\ge t_0$.
Let $A_\infty$ denote $A_t$ evaluated at $\Theta^t=\Theta^\infty$.
Since the terms with $t<t_0$ are discounted by $\rho^{T-t_0}$, letting $T\to\infty$ in Lemma~1 and using $\eta\le\frac{1}{4LH}$ yields
\begin{align}\label{eq:lemma1 lim}
&\limsup_{T\to\infty}\mathbb E[F(\bm w^T)-F^*]
\le\frac{c\,(B_0+A_\infty\mathcal M)}{1-\rho}\\
&\quad\le\frac{6\Gamma^2}{\mu}+\frac{8L\eta\mathcal K\sigma^2}{\mu}
+\frac{6\mathcal KL^2\eta^2}{\mu}\Big[H^2(\Theta^\infty)^2+\frac{J^2}{H^2}\Big]\mathcal M.\notag
\end{align}
Thus, the expected optimality gap converges linearly at rate $\rho$ to a neighborhood of the optimum. 
Since $\mathcal M=O(1)$ as $\eta\to0$, the staleness and local-drift term in \eqref{eq:lemma1 lim} is $O(\eta^2)$ and depends only on the final threshold $\Theta^\infty$, while the mini-batch noise term is $O(\eta)$.
The remaining term $6\Gamma^2/\mu$ arises from data heterogeneity under nonuniform client participation~\cite{wang:2020:nips:tackling}.
It is independent of the staleness control and vanishes for IID data, in which case the optimality gap can be made arbitrarily small by decreasing $\eta$.

Lemma~\ref{lemma:1} provides two guidelines for the design of WOS+. 
First, stale updates affect convergence through $\bm w^t-\bm w^{s(i)}=-\eta\sum_{o=s(i)}^{t-1}\bar{\bm g}^o$, which comprises at most $\Theta^t$ aggregated updates by Assumption~2. 
The resulting error scales with $\eta^2(\Theta^t)^2$, as reflected in $A_t$. 
Hence, bounding the model-version gap bounds the staleness-induced error.
Second, the factor $\rho^{T-1-t}$ discounts the errors incurred in early rounds, and the asymptotic residual in \eqref{eq:lemma1 lim} depends only on $\Theta^\infty$.
A loose threshold in early rounds shortens the cut-off time and allows more rounds within the wall-clock budget, while its staleness contribution to the bound is geometrically discounted.
In contrast, a tight threshold is needed in later rounds. 
Accordingly, starting from the initial threshold $\Theta^0$, WOS+ decreases $\Theta^t$ as training proceeds according to
\begin{align}\label{eq:R tuning}
    \Theta^t = \lceil \Theta^{0}\varphi^t\rceil,
\end{align}
where \(\varphi\in(0,1)\) is a tuning coefficient and \(\lceil\cdot\rceil\) denotes the ceiling function. 
For any \(\Theta^0\ge1\), the schedule in \eqref{eq:R tuning} yields a nonincreasing integer threshold that eventually reaches \(\Theta^\infty=1\). 
While Lemma~\ref{lemma:1} motivates the decreasing direction of \(\Theta^t\), its underlying Assumption~3 may not strictly hold for deep neural networks. 
Thus, the specific geometric form and the value of \(\varphi\) are treated as empirical design choices, which we evaluate in Section~\ref{sec:results} to confirm that the schedule inspired by Lemma~\ref{lemma:1} indeed achieves the best overall performance.

\subsection{An Example}

In this subsection, we illustrate how WOS+ sets the cut-off time in each round using a toy example.

\begin{figure}[t]
	\centering
	\includegraphics[width=0.48\textwidth]{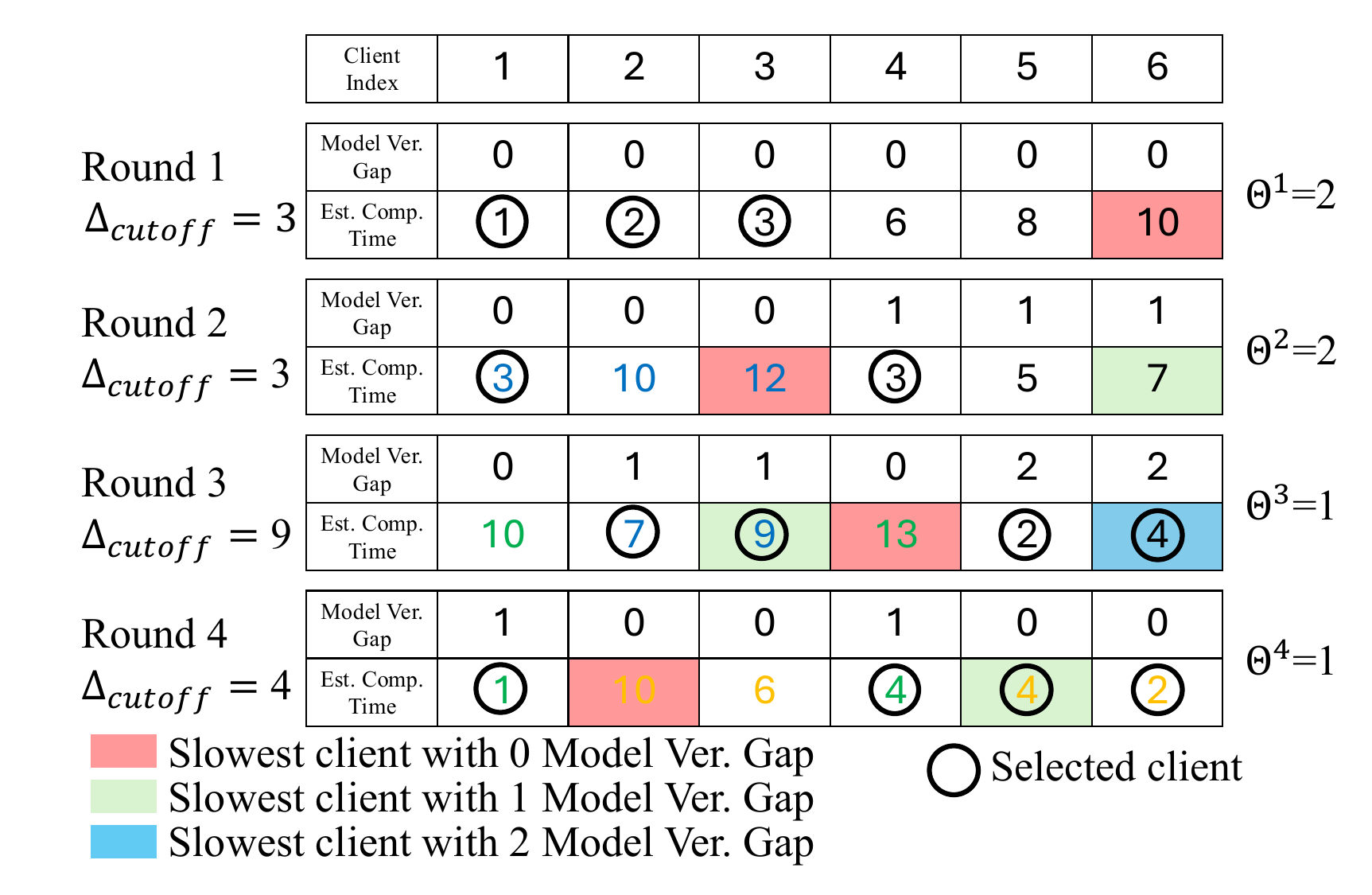}
    \vspace{-0.5cm}
	\caption{Cut-off time setting example.}
	\label{fig:example}
    \vspace{-0.7cm}
\end{figure}

Specifically, we consider four training rounds ($t=1,2,3,4$) and assume negligible communication latency.
The model-version-gap threshold is initialized as $\Theta^{0}=2$ and applied in the first two rounds, and is then tightened to $1$ starting from round $t=3$
(This can be achieved by setting the tuning coefficient $\varphi=0.78$).
We consider six clients indexed by $i\in{1,\ldots,6}$.
The corresponding process is shown in Fig.~\ref{fig:example}.

\subsubsection{Round 1}
In the first round, all clients are training the latest global model, resulting in a model-version gap of 0 for all. 
The maximum computation time of all clients is 10 seconds; hence, we set the cut-off time to $\frac{1}{3}\times10=3.3$ seconds. 
Clients with computation times less than 3.3 seconds---namely, clients 1, 2, and 3---are selected.
By doing so, we can guarantee that the slowest client can complete training within three rounds (if the same or larger cut-off time will be used in the subsequent two rounds)---without violating the model version gap threshold.
It is worth noting that the maximum selected client's computation time is 3 seconds, less than 3.3 seconds; hence, we calibrate the calculated cut-off time for round 1 to $\Delta_{\rm cutoff}^1=3$ seconds.

\subsubsection{Round 2}
In the second round, the model-version gap threshold is still $\Theta^2=2$. 
The selected clients in the previous round (i.e., clients 1, 2, and 3) begin training on the newly updated global model.
Their model-version gaps are reset to 0, and their computation times are re-estimated (e.g., 3\,s, 10\,s, and 12\,s, represented with a new color in the figure). 
Meanwhile, the clients not selected in the previous round (i.e., clients 4, 5, and 6) continue their previous training. 
Their remaining computation times in this round are updated by subtracting the last round’s cut-off time $\Delta_{\rm cutoff}=3$ seconds, and their model-version gaps are incremented by 1.
Now, the clients whose current model-version gap is 0 (i.e., clients 1, 2, and 3) have the maximum computation time of 12 seconds, which is client 3 (background color marked red).
The clients whose current model-version gap is 1 (i.e., clients 4, 5, and 6) have the maximum computation time of 7 seconds, which is client 6 (background color marked green).
Thus, the new cut-off time is set as
\begin{align*}
    \Delta_{\rm cutoff}^2 = \max \left\{ \frac{1}{3} \times 12,\ \frac{1}{2}\times 7 \right\} = 4~\text{seconds}.
\end{align*}
The intuition is that with a model-version gap threshold $\Theta^2=2$, clients with a model-version gap of 0 still have three remaining rounds to complete before hitting the threshold, whereas clients with a model-version gap of 1 have only two remaining rounds.
As a result, among these two groups, we pick the greater one between each group's available cut-off time, ensuring that the other is not violated.
Under this cut-off time, clients 1 and 4 are selected.
Similarly, we calibrate the round 2's cut-off time to the maximum computation time of selected clients, which is 3 seconds.

\subsubsection{Round 3}
In the third round, the model-version gap threshold decreases to $\Theta^3=1$ according to the adaptive threshold rule in \eqref{eq:R tuning}, with $\Theta^0=2$ and $\phi=0.78$ in this example.
The computation times are updated as before.
Since clients 1 and 4 are selected in the previous round, they start fresh training in this round, leading to a model-version gap of 0.
Other clients have their model-version gaps increased by 1.
Since the model-version gap threshold is $\Theta^3=1$ right now, both 
clients \{2, 3, 5, 6\} must finish their training within this round. 
As a result, the cut-off time is set to
\begin{align*}
    \Delta_{\rm cutoff}^3 = \max \left\{ \frac{1}{2} \times 13,\ 9 \right\} = 9~\text{seconds}.
\end{align*}
Hence, clients 2, 3, 5, and 6 are all selected. 
Since the current maximum computation time of the selected client is the same as the cut-off time, there is no need to calibrate.

\subsubsection{Round 4}
In the fourth round, the model-version gap threshold is still $\Theta^4=1$, and there are only two groups of clients left: \{1, 4\} with a model-version gap of 1, and \{2, 3, 5, 6\} with a model-version gap of 0.
Following the previous rule, we determine the cut-off time as 
\begin{align}
    \Delta_{\rm cutoff}^4 = \max \left\{ \frac{1}{2} \times 10,\ 4 \right\} = 5\,\text{seconds},
\end{align}
and calibrate it to $\Delta_{\rm cutoff}=4$ seconds.
This iterative process continues in the same manner for subsequent rounds.

In conclusion, we let $D_i^t$ be client $i$'s remaining computation time in round $t$.
When $\Theta^t=2,\,(t=1,2)$, the calculated cut-off time can be expressed as:
\begin{align}\label{eq:example t=1,2}
    \Delta^t_{\rm cutoff}=\max{\left\{\frac{1}{3} \max_{i: \delta^{t,s(i)}=0} D_i^t, \frac{1}{2}\max_{i: \delta^{t,s(i)}=1} D_i^t,  \max_{i: \delta^{t,s(i)}=2} D_i^t\right\}}.    
\end{align}
When $\Theta^t=1,\,(t=3,4)$, the calculated cut-off time can be expressed as:
\begin{align}\label{eq:example t=3,4}
    \Delta^t_{\rm cutoff}=\max{\left\{\frac{1}{2} \max_{i: \delta^{t,s(i)}=0} D_i^t,  \max_{i: \delta^{t,s(i)}\ge 1} D_i^t\right\}}.    
\end{align}
Both $\Delta_{\rm cutoff}^t$ in \eqref{eq:example t=1,2} and \eqref{eq:example t=3,4} will be further calibrated to 
\begin{align}\label{eq:example}
    \Delta^t_{\rm cutoff}=\max{\{D_i^t\,\big|\,D_i^t\le \Delta_{\rm cutoff}\}}.
\end{align}

\subsection{The General Case}

Through the example in the previous subsection, we aim to extend \eqref{eq:example} to a general case in round $t$
with arbitrary $\Theta^t$.
First, we denote the remaining computation latency for client $i$ in round $t$ as $D_i^t$.
There are two cases for $D_i^t$:
(1) If client $i$ is selected in last round (i.e., $i\in S^{t-1}$), $D_i^t$ will be updated according to 
(\ref{eq-comp latency}). 
(2) If client $i$ is not selected in the last round (i.e., $s(i)<t$, and $i\notin S^{t-1}$), its remaining computation time for this round (i.e, the computation time left to complete $H$ rounds of local iterations after receiving the global model from round $s(i)$) is obtained by subtracting the duration of the last round (denoted as $\Delta^{t-1}_{\rm round}$, refers to as last round's cut-off time plus the communication latency) from the last round's remaining computation time $D_i^{t-1}$, i.e.,
\begin{align}\label{eq-update_comp_latency}
    D^{t}_i=\max\left\{D^{t-1}_i-\Delta^{t-1}_{\rm round},0\right\}.
\end{align}
Therefore, \eqref{eq:example} can be readily extended to \eqref{eq:cutoff} as follows,
\begin{align}\label{eq:cutoff}
    &\Delta_{\rm cutoff}^t = &&\max\Bigg(
        \frac{1}{\Theta^t+1} \max_{i: \delta^{t,s(i)}=0} D_i^t, \frac{1}{\Theta^t} \max_{i: \delta^{t,s(i)}=1} D_i^t,\notag\\
        &&&\ldots,\frac{1}{2} \max_{i: \delta^{t,s(i)}=\Theta^t-1} D_i^t, \max_{i: \delta^{t,s(i)}\ge \Theta^t} D_i^t
    \Bigg),\\
    &\Delta_{\rm cutoff}^{t}=&&\max{\{D_i^t\,\big|\,D_i^t\le \Delta_{\rm cutoff}^{t}\}}.\notag
\end{align}

As shown in equation \eqref{eq:cutoff}, in round $t$,
we partition the clients into $\Theta^t+1$ groups, with each group corresponding to a specific model-version gap. 
However, since the model-version gap decreases monotonically over rounds, a particular situation may arise: 
in the previous round, when the model-version gap threshold was $\Theta^t+1$, those clients belonging to the group $\{\delta^{t,s(i)}=\Theta^t\}$ but not selected will have their model-version gaps increased to $\Theta^t+1$ in the current round, whereas the model-version gap threshold of the current round decreases to $\Theta^t$. 
In other words, some clients now exhibit a model-version gap exceeding the threshold (as in the case of clients 5 and 6 in round 3 in the example). 
Under such circumstances, when designing the cut-off time, these clients are treated equally with those having the model-version gap $\delta^{t,s(i)}=\Theta^t$ together forming a new group $\{\delta^{t,s(i)}\ge \Theta^t\}$, as described in the last term in \eqref{eq:cutoff}.

We further denote the subset of clients selected in the $t$-th round as
\begin{align}\label{eq-selection}
\begin{aligned}
\mathcal{S}^t = \{\,i : D_i^{t} \le \Delta_{\rm cutoff}^t \,\}.
\end{aligned}
\end{align}

This cut-off time rule adopted by WOS+ is a \emph{sound heuristic} rather than a theorem-derived coefficient design. 
It ensures that, even assuming that future cut-off times remain unchanged, each client can be scheduled before its model-version gap exceeds the threshold.

\section{WOS+: Optimizing Uplink  Transmissions}\label{sec:wireless}

\subsection{Transmission Process}
\begin{figure}[t]
	\centering
	\includegraphics[width=0.48\textwidth]{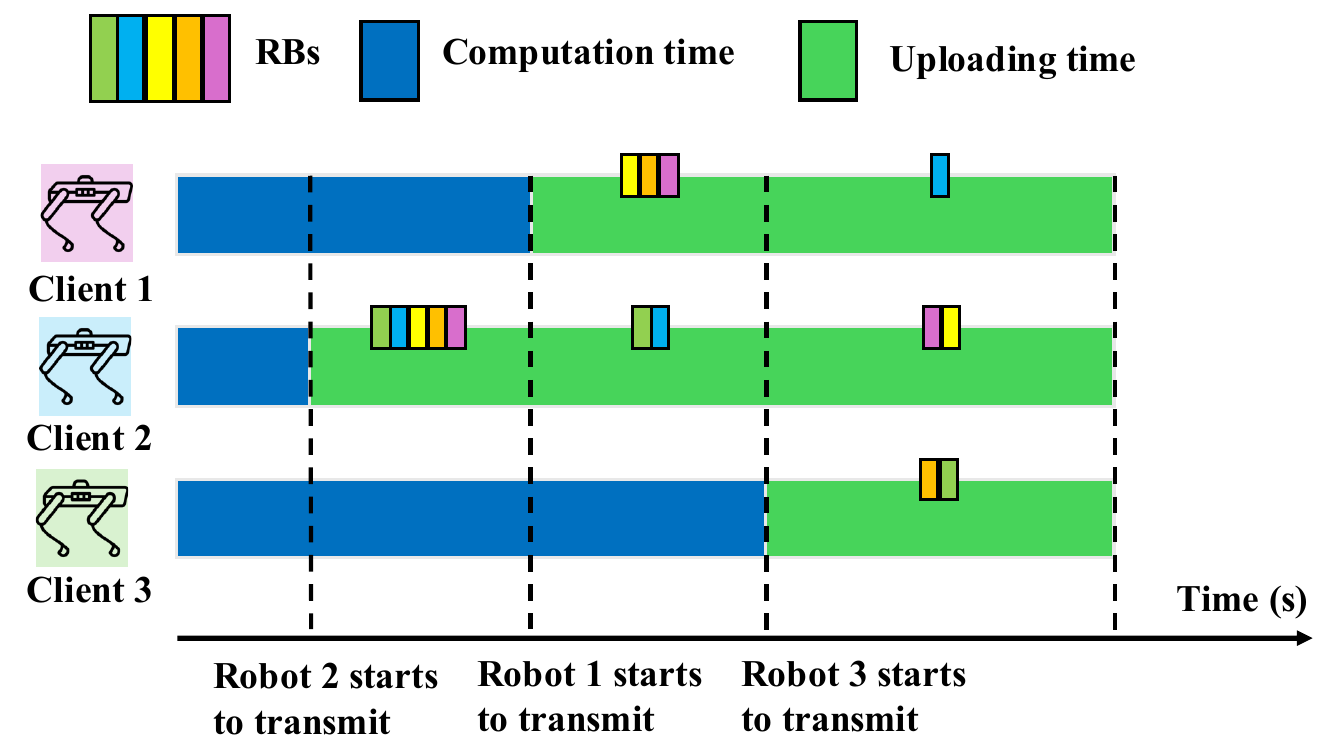}
    \vspace{-0.5cm}
	\caption{RB allocation process.}
	\label{fig-rb_allocation}
    \vspace{-0.7cm}
\end{figure}

Once the subset of clients to be selected in a given round is determined, the UAV proceeds to perform RB allocation, power control, and MCS assignment. 
It is important to note that different clients complete their local training at different times. 
Consequently, the most efficient transmission strategy is to allow each selected client to \emph{begin uploading its local model immediately upon completing its computation}, rather than waiting for all selected clients to finish.
This process is illustrated in Fig.~\ref{fig-rb_allocation}, where the dynamic RB allocation mechanism allows for immediate transmission upon training completion. 
Specifically, once a single selected client (e.g., client 2) finishes its training, it immediately begins uploading with all available RB resources. 
When another selected client (e.g., client 1) subsequently finishes training, the RB allocation is updated to accommodate both clients.
This dynamic and responsive strategy continues until all selected clients complete their uploads. 

\subsection{Problem Formulation}


We model the uplink using an SU-MIMO channel and adopt orthogonal frequency-division multiple access (OFDMA) for multi-user access.
Both client and the server are equipped with 2 antennas.
For each uplink between client $i$ and the UAV server on RB $j$ in frame $\tau$ at round $t$, the $2\times 2$ channel matrix is denoted by
$\bm{H}_{i,j}^t(\tau)\in\mathbb{C}^{2\times2}$. 
To exploit the array gain of the MIMO link while keeping the transceiver complexity low, we adopt single-stream SVD-based beamforming,
which collapses the MIMO channel into an equivalent scalar channel with a power gain determined by the squared largest singular value of the channel matrix as follows
\begin{align*}
    \bm{H}_{i,j}^t(\tau) = \bm{U}_{i,j}^t(\tau)\bm{\Sigma}_{i,j}^t(\tau)(\bm{V}_{i,j}^t(\tau))^H,
\end{align*}
where
\begin{align*}
    \bm{\Sigma}_{i,j}^t(\tau)={\rm diag}(\sigma^t_{i,j,1}(\tau), \sigma^t_{i,j,2}(\tau)),\,\sigma^t_{i,j,1}(\tau)\geq \sigma^t_{i,j,2}(\tau)\geq 0.
\end{align*}
The transmit beamformer is chosen as the first right singular vector $f_{i,j}^t(\tau)=\bm{V}^t_{i,j}(\tau)[:,1]$ and the receive combiner as the first left singular vector $w^t_{i,j}(\tau)=\bm{U}_{i,j}^t(\tau)[:,1]$, both unit-norm. 
This choice maximizes the single-stream instantaneous signal-to-noise (SNR) and collapses the $2\times 2$ MIMO link to an equivalent scalar channel.
We therefore define the effective channel power gain as
\begin{align*}
    \vert\sigma_{i,j}^t(\tau)\vert^2:=(\sigma_{i,j,1}^t(\tau))^2, 
\end{align*}
which is the squared largest singular value of $\bm{H}^t_{i,j}(\tau)$.

Denote $N_0$ and $B$ as the noise density and bandwidth of each RB, respectively, 
and $[\Gamma_\ell,\Gamma_{\ell+1})$ as the SNR threshold range of MCS level $\ell$. 
It is worth noting that while each client~$i$ uses a single MCS level for transmission, the effective MCS supported on each RB that is assigned to client $i$ may differ due to frequency-selective fading and heterogeneous SNRs.
Therefore, we denote $m_{i,j}^t(\tau)\in\{1,2,\ldots L\}$ as the highest MCS level for client $i$ to select with RB $j$, which is determined by the client's reported channel quality indicator (CQI) and can be expressed as follows
\begin{align}\label{eq:cons:mcs level decision}
m_{i,j}^{t}(\tau) = \ell, \quad 
\text{if } \Gamma_{\ell} \le 
\frac{p_{i,j}^{t}(\tau)\big\vert\sigma_{i,j}^{t}(\tau)\big\vert^{2}}{N_{0}B} 
< \Gamma_{\ell+1}.
\end{align}
Given $m_{i,j}^t(\tau)$, all MCS levels up to $m_{i,j}^t(\tau)$ are feasible for client $i$ on RB $j$.
However, if client $i$ selects MCS levels above $m_{i,j}^t(\tau)$ using RB $j$, the data rate will drop to zero.
We denote $R_{i,j,\ell}^t(\tau)$ as client $i$'s achievable data rate on RB $j$ and MCS level $\ell$, 
and $R_\ell$ as the achievable data rate of MCS level $\ell$, which is known under a given spectrum efficiency and bandwidth of each RB. 
Hence, we can express $R_{i,j,\ell}^t(\tau)$ as
\begin{align}\label{eq:cons:mcs level for each rb}
     R_{i,j,\ell}^t(\tau)=\left\{
\begin{aligned}
&R_\ell,&&\quad\text{if}\,\ell\leq m_{i,j}^t(\tau), \\
&0,&&\quad\text{if}\,\ell > m_{i,j}^t(\tau).
\end{aligned}
\right.
\end{align}
There is a trade-off when client $i$ selects the MCS level; that is, a higher $\ell$ results in a higher data rate for some specific RBs but might paralyze others; on the other hand, a lower $\ell$ can include more RBs but all with rarely low data rates.

Denote $Q^t_i(\tau)$ as the amount of local model (in bits) left to be uploaded by client $i$ in frame $\tau$. 
We can estimate the remaining transmission time $T_i^t(\tau)$ for client $i$ in frame $\tau$ as 
\begin{align}\label{eq:T_i}
    T_i^t(\tau) = \frac{Q_i^t(\tau)}{\sum_{j=1}^{M}x_{i,j}^t(\tau)\sum_{\ell=1}^L y_{i,\ell}^t(\tau) R_{i,j,\ell}^t(\tau)},
\end{align}
where the denominator stands for the achievable data rate of client $i$.

Aiming at minimizing the overall transmission time in frame~$\tau$, we formulate the following optimization problem OPT-1 based on the previous discussions.
\begin{align}
\textbf{OPT-1}:&\min && \max_{i \in\mathcal{S}^t(\tau)} T_i^t(\tau)\notag\\
&\text{s.t.} \quad && \text{RB allocation constraint} \; \eqref{eq:cons:rb}, \notag\\
&&& \text{MCS selection constraints}\;\eqref{eq:cons:mcs},\eqref{eq:cons:mcs level decision},\eqref{eq:cons:mcs level for each rb},\notag\\
&&& \text{Power allocation constraint}\;\eqref{eq:cons:power constraint},\notag\\
&&&x_{i,j}^t(\tau) \in \{0,1\} \quad (i \in\mathcal{S}^t(\tau), 1 \le j \le M), \label{eq:cons:rb2}\\
&&&y_{i,\ell}^t(\tau) \in \{0,1\} \quad (i \in\mathcal{S}^t(\tau), 1 \le \ell \le L).\label{eq:cons:mcs2}
\end{align}
Problem OPT-1 is a mixed integer nonlinear programming (MINLP) problem due to the continuous power control variable $p_{i,j}^t(\tau)$, binary RB allocation variable $x_{i,j}^t(\tau)$, and MCS assignment variable $y_{i,\ell}^t(\tau)$, 
and non-linear objective function and constraint \eqref{eq:cons:power constraint}.

We next reformulate OPT-1 into an equivalent integer linear program (ILP).
First, we define the denominator in \eqref{eq:T_i} as $r^t_i(\tau)$, i.e.,
\begin{align*}
    r^t_i(\tau)\triangleq \sum_{j=1}^Mx_{i,j}^t(\tau)\sum_{\ell=1}^L y_{i,\ell}^t(\tau)R_{i,j,\ell}^t(\tau).
\end{align*}
Minimizing $\max_{i\in\mathcal{S}^t(\tau)} T_i^t(\tau)$ is equivalent to maximizing $\min_{i\in\mathcal{S}^t(\tau)} r_i^t(\tau)/Q_i^t(\tau)$.
To linearize the min-max objective, we introduce an auxiliary variable $\lambda$ and enforce
$r_i^t(\tau)\ge \lambda Q_i^t(\tau)$ for all $i\in\mathcal S^t(\tau)$.

We further eliminate the continuous power control variable $p_{i,j}^t(\tau)$.
Under the 5G-NR MCS table 6.1.4.1-1~\cite{ETSI38214}, the achievable rate is piecewise constant with respect to SNR.
Thus, for any scheduled client~$i$, RB~$j$, and MCS level~$\ell$, allocating power above the minimum required to satisfy $\mathrm{SNR}\ge \Gamma_\ell$ does not increase the data rate and is suboptimal.
Hence, without loss of optimality, an optimal solution admits the threshold-power structure
\begin{align}\label{eq:pthreshold}
p_{i,j}^t(\tau)=\sum_{\ell=1}^L \frac{\Gamma_\ell N_0B}{|\sigma_{i,j}^t(\tau)|^2}\,x_{i,j}^t(\tau)y_{i,\ell}^t(\tau).
\end{align}
Substituting \eqref{eq:pthreshold} into \eqref{eq:cons:power constraint} eliminates $p_{i,j}^t(\tau)$ and yields a linear power constraint in terms of $x_{i,j}^t(\tau)y_{i,\ell}^t(\tau)$.
Moreover, enforcing \eqref{eq:pthreshold} implies that whenever $x_{i,j}^t(\tau)y_{i,\ell}^t(\tau)=1$, RB~$j$ is assigned to client~$i$ and the resulting SNR satisfies $\mathrm{SNR}_{i,j}^t(\tau)\ge \Gamma_\ell$.
Therefore, for any active $(i,j,\ell)$, $R_{i,j,\ell}^t(\tau)=R_\ell$. 
The feasibility mapping in \eqref{eq:cons:mcs level decision} and \eqref{eq:cons:mcs level for each rb} becomes redundant, and we can directly use the MCS-table rate $R_\ell$.

To linearize the bilinear term $x_{i,j}^t(\tau)y_{i,\ell}^t(\tau)$ in \eqref{eq:pthreshold},
we leverage the 
reformulation linearization technique (RLT)~\cite{Hou2014:Book:AppliedOptimizationWirelessNetworks, Sherali1999:Book:RLT} by introducing an auxiliary variable $z_{i,j,\ell}^t(\tau)=x_{i,j}^t(\tau)y_{i,\ell}^t(\tau)$.
The following four RLT constraints are added along the way:
\begin{align}\label{eq:cons:auxiliary}
    \begin{aligned}
        z_{i,j,\ell}^t(\tau)&\leq x_{i,j}^t(\tau),\\
        z_{i,j,\ell}^t(\tau)&\leq y_{i,\ell}^t(\tau),\\
        z_{i,j,\ell}^t(\tau)&\geq x_{i,j}^t(\tau)+y_{i,\ell}^t(\tau)-1,\\
        z_{i,j,\ell}^t(\tau)&\geq 0.
    \end{aligned}
\end{align}

Moreover, given the expression of $z_{i,j,\ell}^t(\tau)$, previous transmission rate constraint  $r_i^t(\tau)\ge \lambda Q_i^t(\tau)\,(\forall i\in\mathcal{S}^t(\tau))$ can be written as
\begin{align}\label{eq:normalized transmit rate}
    \sum_{j=1}^M\sum_{\ell=1}^L z_{i,j,\ell}^t(\tau)R_\ell \ge \lambda Q_i^t(\tau),\forall i\in\mathcal S^t(\tau),
\end{align}
and power in \eqref{eq:pthreshold} is constrained as
\begin{align}\label{eq:opt2power}
    \sum_{j=1}^M\sum_{\ell=1}^L
\frac{\Gamma_\ell N_0Bz_{i,j,\ell}^t(\tau)}{|\sigma_{i,j}^t(\tau)|^2}
\le P^{\max},\forall i\in\mathcal S^t(\tau).
\end{align}

We therefore transform Problem OPT-1 to Problem OPT-2 as follows:
\begin{align}
\textbf{OPT-2:}\,
&\max&&\lambda \notag\\
&\text{s.t.}&&\text{RB allocation constraint}\;\eqref{eq:cons:rb},\notag\\
&&&\text{MCS selection constraint}\;\eqref{eq:cons:mcs},\notag\\
&&&\text{RLT constraint}\;\eqref{eq:cons:auxiliary},\notag\\
&&&\text{Transmission rate constraint}\;\eqref{eq:normalized transmit rate}, \notag\\
&&&\text{Power constraint}\;\eqref{eq:opt2power}, \notag\\
&&&x_{i,j}^t(\tau),y_{i,\ell}^t(\tau),z_{i,j,\ell}^t(\tau)\in\{0,1\}. \notag
\end{align}
In problem OPT-2, both the objective and constraints are linear, making it an ILP problem, which can be efficiently solved using off-the-shelf ILP solvers such as Gurobi~\cite{gurobi}.

\subsection{Complexity and Practical Implementation}
Here, we analyze the computational complexity of OPT-2.
Let $|S^t(\tau)|$ denote the number of active clients in frame $\tau$.
OPT-2 contains $|S^t(\tau)| M$ RB-allocation variables $x_{i,j}^t(\tau)$, $|S^t(\tau)| L$ MCS-selection variables $y_{i,\ell}^t(\tau)$, and $|S^t(\tau)| ML$ RLT auxiliary variables $z_{i,j,\ell}^t(\tau)$.
Hence, the total number of binary variables is $|S^t(\tau)|(M+L+ML)$.
The number of constraints is dominated by the RLT constraints in \eqref{eq:cons:auxiliary}, and is therefore on the order of $\mathcal{O}(|S^t(\tau)| ML+|S^t(\tau)|+M)$. 
Since OPT-2 is an ILP problem, the worst-case complexity is exponential in the number of binary variables.
However, in our considered system, $M$ and $L$ are moderate, and $|S^t(\tau)|$ is usually much smaller than $N$ because $S^t(\tau)$ only includes clients that have completed local computation but have not finished uploading.

A major concern is that, in practice, a selected client may still fail to complete its uplink transmission within a reasonable time due to poor wireless channel conditions.
Therefore, WOS+ imposes a \emph{uplink transmission timeout} $\Pi_1$ for each selected client.
If a selected client cannot finish uploading its local update within this limit, the update is discarded and is not included in the aggregation.
The client then receives the latest global model in a subsequent broadcast and restarts local training from the updated model.
This timeout rule prevents the system from waiting indefinitely for clients experiencing severe channel degradation, while ensuring that overly stale updates are not aggregated.
Similarly, to avoid excessive delay caused by extreme stragglers, a practical implementation can impose a \emph{local computation timeout} $\Pi_2$. 
If a client cannot complete its local training within this limit, its outdated local computation is discarded, and the client restarts from the latest global model in a later round.

\section{WOS+: Putting Computation and Communication Together}
This section analyzes the transmission optimization outcomes across different scenarios and integrates them with the cut-off time design of WOS+.

We denote the duration of a frame as $\Delta_{\rm frame}$. 
There are two cases for the solution of Problem OPT-2.

(i) If the objective of Problem OPT-2 is no less than $1/\Delta_{\rm frame}$ (meaning that transmitting the remaining model parameters for all currently available clients can be completed within a single frame duration) and all clients in $\mathcal{S}^t$ have finished local training by the beginning of frame $\tau$, then all clients in $\mathcal{S}^t(\tau)$ can finish their transmission in frame $\tau$ and thus the current round $t$ ends.

(ii) Otherwise, i.e., some clients in $\mathcal{S}^t(\tau)$ cannot finish their transmissions in frame $\tau$ or some clients are still training their models in frame $\tau$, we need to solve an optimization problem for the next frame.
In frame $\tau+1$, a client's $Q_i^{t}(\tau+1)$ (where $i\in \mathcal{S}^t(\tau)$) is updated as follows,
\begin{align}\label{eq-update_frame}
    Q_i^t(\tau+1) = \max\left\{Q_i^t(\tau)-\Delta_{\rm frame}\cdot\sum_{j=1}^M\sum_{\ell=1}^Lz_{i,j,\ell}^t(\tau)R^\ell, 0\right\}.
\end{align}
As for clients are still training their models in frame $\tau$,
if a client becomes ready in frame $\tau+1$, i.e., $i\in \mathcal{S}^t(\tau+1) - \mathcal{S}^t(\tau)$, its $Q_i^{t}(\tau+1)$ is initialized as the size of its local model.
Here, $\mathcal{S}^t(\tau+1)$ denotes the set of clients that have finished local training but have not completed uploading by the beginning of frame $\tau+1$, namely,
\begin{align}\label{eq:define tau+1}
\mathcal{S}^t(\tau\!+\!1)
= \Bigl\{\, i:
D_i^t \le \tau\Delta_{\rm frame} < D_i^t + \sum_{j=1}^{\tau} T_i^t(j)
\Bigr\}.
\end{align}

The overall FL algorithm will proceed in rounds until a preset wall-clock time deadline is reached.
The pseudo-code for WOS+ is summarized in Algorithm~\ref{alg-1}.


\begin{algorithm}[t]
\caption{WOS+: Wait-for-Optimal-Set}
\label{alg-1}
\begin{algorithmic}[1]
\REQUIRE clients set $\{1,2,\ldots N\}$, RBs set $\{1,2,\ldots,M\}$, MCS table,
initial model-version gap threshold $\Theta^{0}$, a wall-clock time deadline for FL. 
\STATE Estimate computation time $\{D_{i}^{0}\}_{i=1}^N$ 
by (\ref{eq-comp latency}).
\FOR{$t=0,1,2,\ldots,$}
\STATE Calculate current model-version gap threshold $\Theta^t$ based on \eqref{eq:R tuning}.
\STATE Based on $\Theta^t$ and $\{D_{i}^t\}_{i=1}^N$, calculate the cut-off time $\Delta_{\rm cutoff}^t$ using (\ref{eq:cutoff}).
\STATE Select clients set $\mathcal{S}^t$ by (\ref{eq-selection}).
\STATE When the first client $i \in \mathcal{S}^t$ completes its computation, set its $Q_i^t(0)$ as the size of its local model and initialize $\mathcal{S}^t(0) = \{ i \}$.
\FOR{$\tau=0,1,2,\ldots,$}
\STATE Solve OPT-2 for RB allocation ${x}_{i,j}^t(\tau)$, MCS level selection $y_{i,\ell}^t(\tau)$, and power allocation $p_{i,j}^t(\tau)$.
\IF{the objective of Problem OPT-2 is no less than $1/\Delta_{\rm frame}$ all clients in $\mathcal{S}^t$ have finished local training by the beginning of frame $\tau$}
\STATE break
\ELSE
\STATE Calculate the set $\mathcal{S}^t(\tau+1)$ by \eqref{eq:define tau+1}.
\IF{$i \in \mathcal{S}^t(\tau)$}
\STATE Set its $Q_i^t(\tau+1)$ by (\ref{eq-update_frame})    
\ELSIF{$i \in \mathcal{S}^t(\tau+1) - \mathcal{S}^t(\tau)$}
\STATE Initialize its $Q_i^t(\tau+1)$ as the size of its local model.
\ENDIF
\ENDIF
\ENDFOR
\IF{the wall-clock time deadline is met}
\STATE break
\ELSE
\IF{client $i \in \mathcal{S}^t$}
\STATE Set $D^{t+1}_i$ by (\ref{eq-comp latency}).
\ELSE
\STATE Set $D^{t+1}_i$ by (\ref{eq-update_comp_latency}).
\ENDIF
\ENDIF
\ENDFOR
\end{algorithmic}
\end{algorithm}

\section{Performance Evaluation}\label{sec:results}
In this section, we evaluate the performance of WOS+ and compare it to ``Wait-for-all", ``Wait-for-one", and two ``Wait-for-$K$" baselines.
\subsection{Experimental Setting}\label{subsec:exp setting}
\textbf{Communication setting:}
We consider a single UAV hovering at a fixed altitude of 100 meters, acting as the central server for model aggregation. 
A total of $N=20$ robots are randomly distributed within a circular area of 100 meters radius, centered at the UAV's ground projection. 
The system is allocated a total bandwidth of 10 MHz, where the bandwidth used for model upload is divided into $M=40$ RBs, with each RB having a bandwidth of $B=180$ KHz. 
The remaining bandwidth is reserved for the downlink model broadcast. 
Under this setting, the downlink transmission time can be ignored.
For each uplink between robot $i$ and the UAV on RB $j$ at frame $\tau$ in round $t$, we generate the effective baseband channel
$\bm{H}_{i,j}^t(\tau)\in\mathbb{C}^{2\times2}$ as
$\bm{H}_{i,j}^t(\tau)=\gamma_i^{1/2}\tilde{\bm{H}}_{i,j}^t(\tau)$,
where $\tilde{\bm{H}}_{i,j}^t(\tau)$ has i.i.d.\ entries distributed as $\mathcal{CN}(0,1)$ (Rayleigh fading), and
$\gamma_i\triangleq 10^{-\mathrm{PL}(d_i)/10}$ captures the distance-dependent attenuation.
The path loss (in dB) follows the log-distance model
$\mathrm{PL}(d_i)=\mathrm{PL}_0+10\alpha\log_{10}(\frac{d_i}{d_0})$,
with $d_0=1$~m.
The noise power spectral density is set to $N_0 = -174\,\mathrm{dBm/Hz}$, and the maximum transmit power of each robot is $P^{\rm max}=23$\,dBm.

The maximum speed for the robot is 1.6 meters per second, which results in a channel coherence time around 50\,ms. 
Hence, in our simulation, we set the length of the scheduling frame to $\Delta_{\rm frame}=50$\,ms.
Moreover, robots move within the circular deployment area according to a bounce-back mobility model. 
Specifically, when a robot reaches the boundary of the area, its moving direction is reflected so that it remains inside the predefined area of interest. 
This mobility model matches area-reconnaissance scenarios, where the mission of the autonomous robots is to survey a given area.

\textbf{Learning setting:}
A deep neural network (DNN) with two hidden layers (model size of $314$\,KB) is used to train the MNIST dataset~\cite {deng2012mnist}. 
A convolutional neural network (CNN) with two convolutional and three fully connected layers (with a model size of $1.7$\,MB) is employed to train the Fashion-MNIST~\cite {xiao2017fashion} and CIFAR-10~\cite{cifar10} datasets.
To simulate a non-IID scenario, we consider both label-distribution skew and quantity skew. 
For label-distribution skew, the training data are partitioned across robots according to a Dirichlet distribution with concentration parameter $\alpha=0.01$, where a smaller $\alpha$ corresponds to stronger label heterogeneity.
For quantity skew, robots are assigned different numbers of training samples through a bounded uniform random allocation, while ensuring that the entire training set is used. 
As a result, different robots may have both different label distributions and different local dataset sizes.

The aggregation weight for client $i$ in round $t$ is designed as 
\begin{align}\label{eq:beta}
    \beta_i^t = \frac{\kappa^{\delta^{t,s(i)}}}{\sum_{i^{\prime}\in\mathcal{S}^t}\kappa^{\delta^{t,s(i^{\prime})}}},\,\forall\,i\in\mathcal{S}^t.
\end{align}
The parameter $\kappa \in (0,1]$ is a constant introduced to ensure that $\beta^t_i$ increases as $\delta^{t,s(i)}$ decreases, thereby assigning greater weight to clients with fresher local models during aggregation and promoting their greater contribution to the global update.
The coefficient $\kappa$ is set to $\kappa=0.7$, and the learning rate is set to $\eta = 0.05$. 
The model-version gap threshold tuning coefficient is set to $\varphi=0.98$. 
The initial model-version gap is set to $\Theta^{0}=4$. 
The number of local iterations per round to train the MNIST, Fashion-MNIST, and Cifar-10 datasets is $H =\{5, 5, 10\}$ for each robot, and the batch size is fixed at $|\mathcal{B}_i| = \{16, 16, 64\}$.
Uplink transmission timeout $\Pi_1$ and local computation timeout $\Pi_2$ are both set to $\Pi_1=\Pi_2=10$\,s.

\textbf{Baselines:}
We compare the proposed scheme against four SOTA baselines: ``Wait-for-all"~\cite{mcmahan2017communication}, ``Wait-for-one"~\cite{xie2020zeno++}, ``Wait-for-$K$-1"~\cite{wu2020safa} (which selects $K$ based on last round state), and ``Wait-for-$K$-2"~\cite{hu2023scheduling} (which selects $K$ based on channel states).
We also consider a variant of WOS+ with fair participation (FP), denoted as WOS+w/FP.
This baseline is designed to evaluate whether enforcing a minimum participation frequency can reduce the accuracy fluctuation caused by heterogeneous client participation. 
WOS+w/FP first computes the cut-off time using the original WOS+ rule. 
Then, it checks each client's participation count within a sliding window of the most recent $W$ rounds.
If a client participates fewer than $q$ times in this window, it is regarded as a fairness-deficient client. 
The cut-off time is then extended, if necessary, to include these fairness-deficient clients.
In our experiments, we set $W=5$ and $q=2$.

The wireless and learning settings for all baselines are kept consistent with WOS+. 
For the baselines' uplink transmission, we adopt a round-robin scheduling algorithm~\cite{hahne1991:jsac:roundrobin}, where selected clients take turns uploading their local models over the uplink channel.

Each experiment is repeated over five independent runs.
All figures present the average performance, where shaded regions and box plots depict the run-to-run variation.

\subsection{Results}
In this section, we first provide results for WOS+ through a case study.
Then we evaluate WOS+'s performance under varying system parameters.  

\subsubsection{Case Study}

\begin{figure*}[!t]
	\centering
	\subfloat[MNIST]{
		\begin{minipage}[b]{0.31\textwidth}
            \includegraphics[width=1\textwidth]{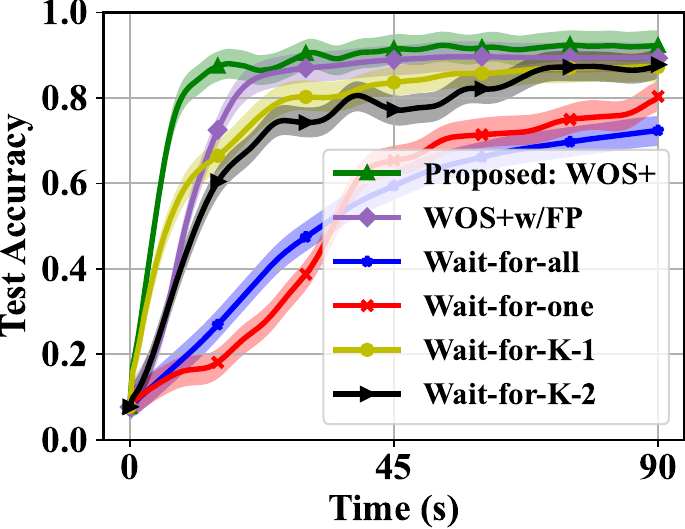} 
		\end{minipage}
	}\label{fig-mnist}
    \subfloat[Fashion-MNIST]{
        \begin{minipage}[b]{0.31\textwidth}
            \includegraphics[width=1\textwidth]{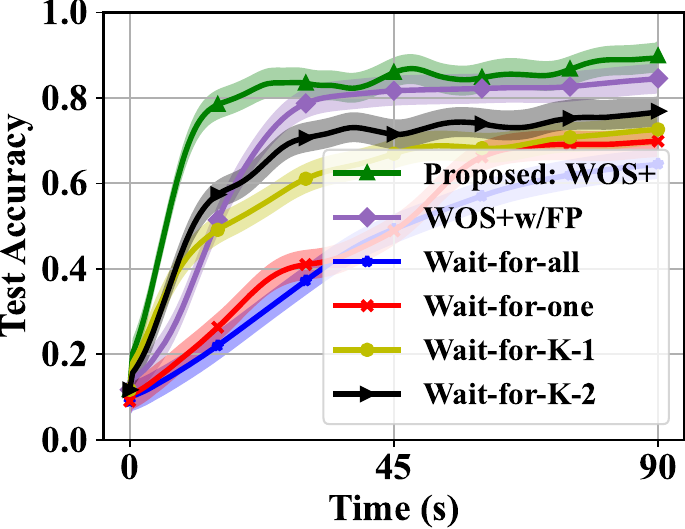}
        \end{minipage}
        }\label{fig-fminst}
    \subfloat[Cifar10]{
		\begin{minipage}[b]{0.31\textwidth}
            \includegraphics[width=1\textwidth]{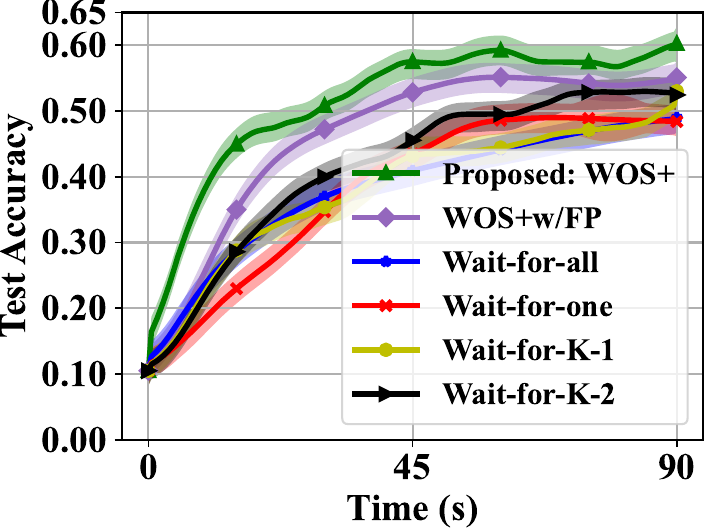} 
		\end{minipage}
	}\label{fig-cifar}
	\caption{Test accuracy comparison under three different datasets. $N = 20$, $M=40$.}
	\label{fig:test_accuracy_three}
    \vspace{-3mm}
\end{figure*}

\textbf{Learning performance:}
We begin by comparing the learning performance of all methods, as illustrated in Fig.\,\ref{fig:test_accuracy_three} (a), (b), and (c).
The wall-clock time deadline is set to 90 seconds for all three datasets.
The results indicate that, within this given time budget, our proposed WOS+ approach achieves both faster convergence and higher final model accuracy.

The ``Wait-for-all" method exhibits the worst performance due to its reliance on the slowest robot in each round, which significantly hampers system efficiency. 
The ``Wait-for-one" has achieved a certain level of improvement, mainly due to its ability to overcome the straggler effect.
The two ``Wait-for-$ K$” baselines yield similar outcomes, demonstrating moderate improvements over ``Wait-for-one"---benefiting from a balance between fully synchronous and fully asynchronous aggregation. 
However, these methods still suffer from limited adaptability to dynamic computation and communication conditions due to the fixed number of selected robots $K$ in every round.

In contrast, our proposed WOS+ method adaptively adjusts the round duration based on each robot's computation time and model-version gap, while simultaneously performing dynamic RB allocation to maximize bandwidth utilization and aggregation efficiency.
We further compare WOS+ with WOS+w/FP to evaluate the effect of adding a minimum participation-frequency requirement. 
In our tested configuration (\(W=5\), \(q=2\), and a 90-second deadline), WOS+w/FP slightly smooths the accuracy curves but yields a lower average test accuracy than WOS+, as shown in Fig.~\ref{fig:test_accuracy_three}. 
This occurs because the fairness rule extends cut-off times to accommodate under-participating clients, thereby reducing the total number of aggregation rounds completed within the fixed time budget. 
However, as our empirical evaluation is not exhaustive, we make no claim that this performance penalty can be generalized.
That is, the impact of participation fairness could be problem-dependent, governed by the delicate trade-off between improved client representation and the overhead of additional waiting.

\begin{figure*}[!t]
    \centering
    \begin{minipage}[t]{0.33\textwidth}
        \centering
        \includegraphics[width=\textwidth]{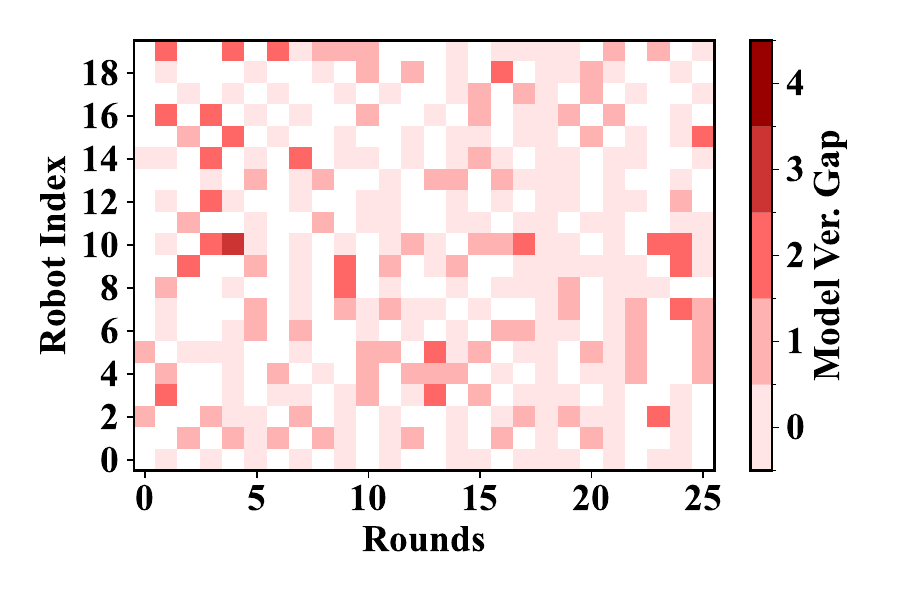}
        \caption{Robot selection detail in each round.}
        \label{fig-selection}
    \end{minipage}\hfill
    \begin{minipage}[t]{0.27\textwidth}
        \centering
        \includegraphics[width=\textwidth]{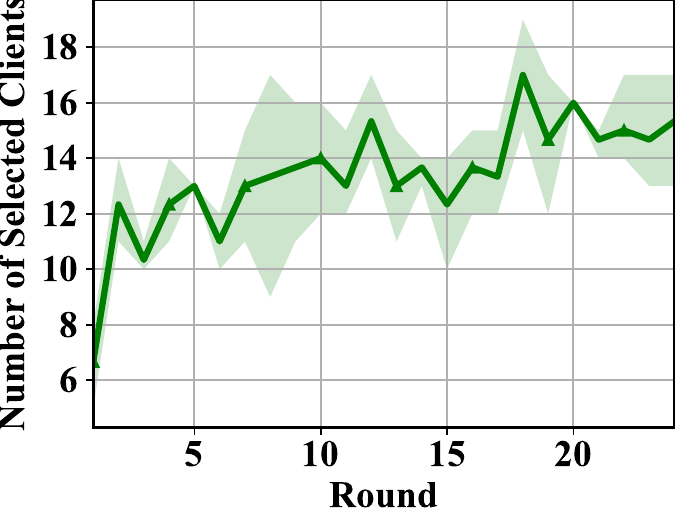}
        \caption{Number of selected robots in each round.}
        \label{fig-number_selection}
    \end{minipage}\hfill
    \begin{minipage}[t]{0.27\textwidth}
        \centering
        \includegraphics[width=\textwidth]{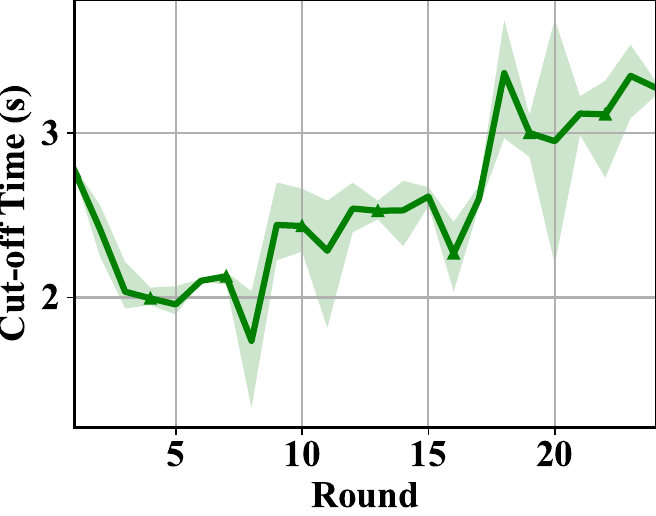}
        \caption{Cut-off times in each round.}
        \label{fig:cutoff time}
    \end{minipage}
    \vspace{-0.5cm}
\end{figure*}


\textbf{Client selection and cut-off time design process:}
Figs.~\ref{fig-selection}, \ref{fig-number_selection}, and \ref{fig:cutoff time} further illustrate the client selection process across rounds.
As shown in Fig.~\ref{fig-selection}, the x-axis represents the round index, the y-axis represents the index of robots, the colored squares indicate the robots selected in that round, with the color intensity representing the model-version gap value of the selected robots. 
The results show that no robot was left unselected for five consecutive rounds at the beginning, meaning the model-version gap did not exceed 4 initially (which is the initial model-version gap threshold).
Moreover, since $\Theta^t$ decreases as the number of rounds $t$ increases, we can observe from Fig.~\ref{fig-selection} that the selection frequency of the robots gradually increases, indicating that as $\Theta^t$ decreases, more robots are selected in each round.
Also, as shown in Fig.~\ref{fig-number_selection}, WOS+ adaptively adjusts the cut-off time, resulting in a varying number of selected robots per round, and the number of robots selected in each round gradually increases.
To further illustrate the adaptive behavior of WOS+, 
Fig.~\ref{fig:cutoff time} shows the cut-off time over training rounds.
More specifically, according to \eqref{eq:cutoff}, a smaller threshold $\Theta^t$ in later rounds results in a larger cut-off time to accommodate aging updates.
This explains the generally rising trend of the cut-off times observed in Fig.~\ref{fig:cutoff time}. 
The round-to-round fluctuations arise from dynamic changes in clients' remaining computation times and model-version gaps.

\subsubsection{Varying System Parameters}
In this section, we further examine the behavior of WOS+ by varying some key system parameters.

\begin{figure}[!t]
	\centering
	\includegraphics[width=0.28\textwidth]{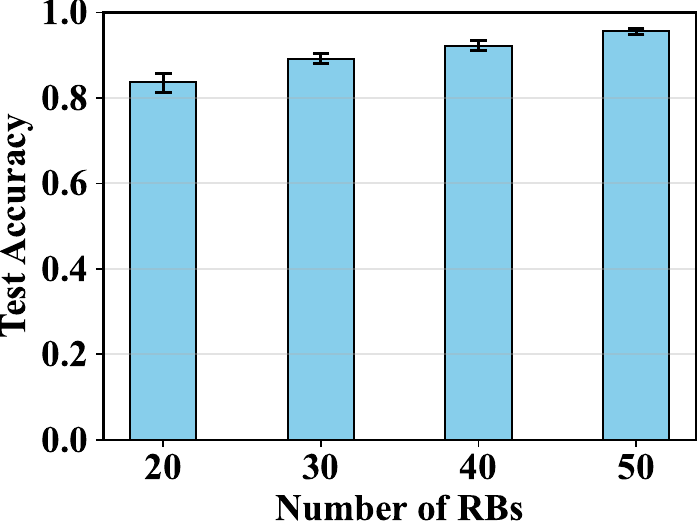}
    \vspace{-0.3cm}
	\caption{Test accuracy across different numbers of RBs.}
	\label{fig-different_RBs}
    \vspace{-0.4cm}
\end{figure}

\textbf{Varying Number of RBs:}
First, we vary the number of RBs by setting $M=20$, $30$, and $50$.
In Fig.~\ref{fig-different_RBs}, we observe that increasing the number of RBs (i.e., expanding the available bandwidth resources) enhances learning performance. 
This improvement is primarily attributed to faster model transmission, which reduces the time required for each communication round and thereby allows for more rounds within the fixed time budget.

\begin{figure}[!t]
	\centering
	\includegraphics[width=0.28\textwidth]{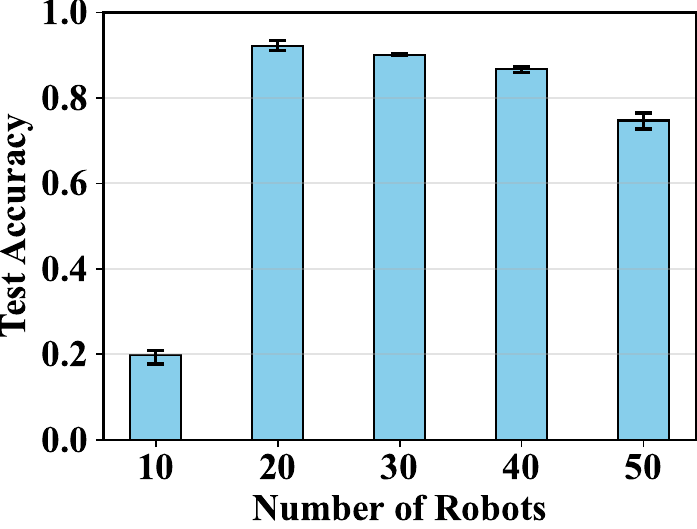}
    \vspace{-0.3cm}
	\caption{Test accuracy across different numbers of robots.}
	\label{fig-different_UEs}
    \vspace{-0.4cm}
\end{figure}

\textbf{Varying Number of Robots:}
We vary the number of robots by setting $N=10,20,30,40,50$.
As shown in Fig.~\ref{fig-different_UEs}, increasing the number of robots from $N=10$ to $N=20$ improves the final test accuracy, since more robots provide more training data for the FL process.
However, when $N$ further increases, the final accuracy does not continue to improve.
This is because a larger number of robots also increases the communication and scheduling load.
Under the same wall-clock training deadline, the additional data may no longer compensate for the increased system overhead, leading to lower final test accuracy.

\begin{figure}[!t]
	\centering
	\includegraphics[width=0.28\textwidth]{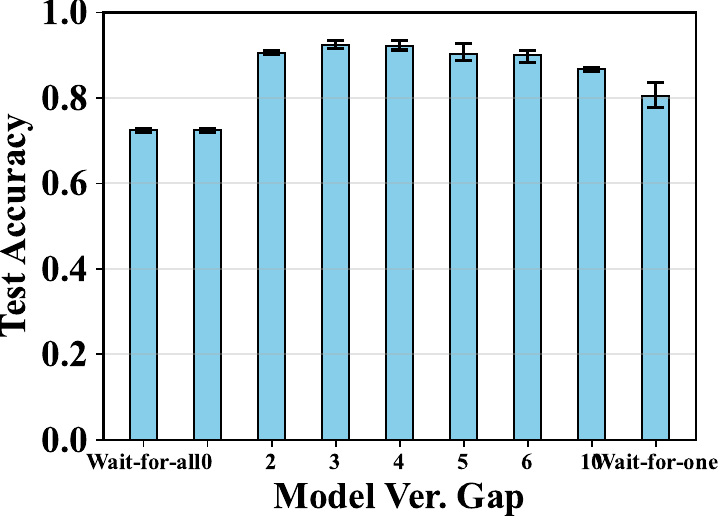}
    \vspace{-0.3cm}
	\caption{Test accuracy across different settings for $\Theta^{0}$.}
	\label{fig-different_mgvs}
    \vspace{-0.4cm}
\end{figure}

\textbf{Varying Initial Model-Version Gap Thresholds:}
In the case study, we set the initial model-version gap threshold to $\Theta^{0}=4$, representing a mild tolerance of the outdated models. 
Now we set different values for $\Theta^{0}$, to simulate how different levels of tolerance towards the outdated models influence the performance.
First, we can observe two extreme schemes from Fig.~\ref{fig-different_mgvs}.
When $\Theta^{0}=0$, WOS+ effectively degenerates into the ``Wait-for-all" scheme, as the system enforces zero tolerance for staleness. 
Conversely, for a large $\Theta^{0}$ such as $\Theta^{0}=10$, WOS+ performs poorly but still surpasses the ``Wait-for-one" scheme significantly, thanks to its adaptive reduction of $\Theta$, which gradually corrects the adverse impact of large model-version gap tolerated early on.
These observations highlight the role of $\Theta^{0}$ as a critical tuning parameter for balancing aggregation freshness and scheduling flexibility. 
The tuning of $\Theta^{0}$ depends on various factors, such as model complexity, channel conditions, and robots' computation capabilities, which makes it extremely difficult to determine an optimal $\Theta^{0}$. Under our current simulation setup, it can be observed that the best model performance is achieved when $\Theta^{0} = 4$.

\begin{figure}[!t]
	\centering
	\includegraphics[width=0.28\textwidth]{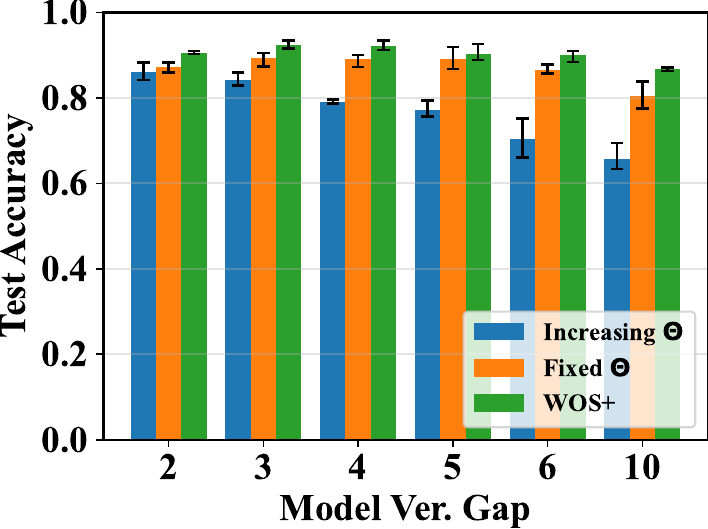}
    \vspace{-0.3cm}
	\caption{Test accuracy across fixed and adaptive settings of $\Theta^t$.}
	\label{fig-fix and adaptive}
    \vspace{-0.3cm}
\end{figure}

\textbf{Varying Trend of $\Theta^t$:}
Lemma~\ref{lemma:1} suggests that $\Theta^t$ should follow a decreasing trend, as in \eqref{eq:R tuning}.
However, Lemma~\ref{lemma:1} may not hold under certain deep learning scenarios.
Thus, we consider the other two settings: 
(1) fixing $\Theta^t=\Theta^{0}$,
and (2) adaptively increasing $\Theta^t$, i.e., rewrite \eqref{eq:R tuning} as $\Theta^t=\lfloor \Theta^{0}\frac{1}{\varphi^t}\rfloor$, where $\lfloor\cdot\rfloor$ denotes the flooring function.
As shown in Fig.\,\ref{fig-fix and adaptive}, the decreasing strategy used in WOS+ consistently outperforms the ``Fixed $\Theta$" and ``Increasing $\Theta$" strategies.

\begin{figure}[!t]
	\centering
	\includegraphics[width=0.28\textwidth]{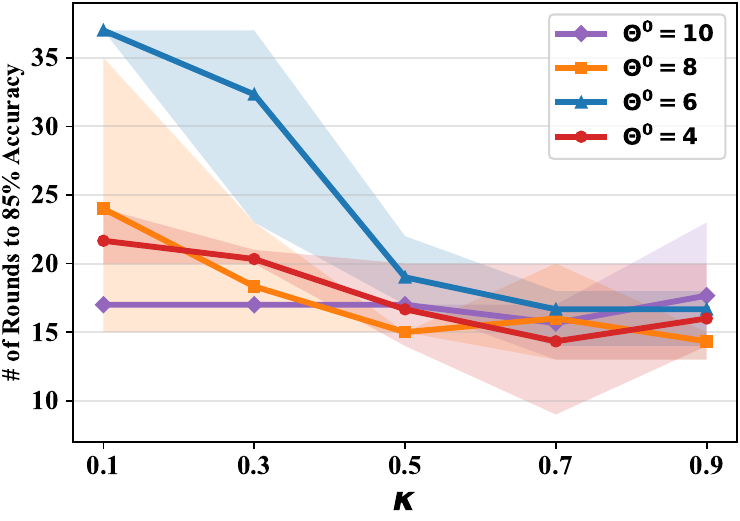}
    \vspace{-0.3cm}
	\caption{Number of rounds to reach 85\% test accuracy with different $\Theta^0$ under varying $\kappa$ in MNIST dataset.}
	\label{fig:varying kappa}
    \vspace{-0.6cm}
\end{figure}

\textbf{Varying aggregation coefficient $\kappa$:}
We further evaluate the impact of the aggregation coefficient $\kappa$ in the model-version gap-aware aggregation weight \eqref{eq:beta}.
Recall that $\kappa\in(0, 1]$ controls how aggressively stale updates are down-weighted.
When $\kappa=1$, all selected clients are assigned equal weights regardless of their model-version gaps; when $\kappa$ is small, stale updates receive much smaller weights. 
In Fig.~\ref{fig:varying kappa}, we vary $\kappa$ over $\{0.1,0.3,0.5,0.7,0.9\}$ under different initial model-version gap thresholds $\Theta^0=\{4,6,8,10\}$, while keeping all other parameters unchanged.
The result shows that WOS+ achieves stable performance for moderate values of $\kappa$.
When $\kappa$ is too small, the aggregation becomes dominated by the freshest clients, which may reduce the diversity of the aggregated update under non-IID data. 
When $\kappa$ is too large, stale updates receive excessive weights, weakening the benefit of model-version gap-aware aggregation.
The default setting $\kappa=0.7$ strikes a good balance between update freshness and data diversity and achieves consistently strong performance across different initial model-version gap thresholds.

\section{Conclusion}\label{sec:conclusion}
This paper addressed the challenge of determining the value of $K$ in the ``Wait-for-$K$” scheme from both computation and communication perspectives. 
A novel client selection and model aggregation algorithm terms Wait-for-optimal-set (WOS+) is introduced.
From the computation perspective, WOS+ dynamically adjusts per-round cut-off time, preventing overly stale updates from contaminating the global model while avoiding wasting precious time for clients who are not in urgent for aggregation.
Also, WOS+ adaptively tunes the model-version gap threshold in each round, so that as training progresses, the local models' freshness constraint is tightened, leading to higher convergence accuracy.
From the communication perspective, WOS+ explicitly incorporates practical wireless transmission constraints by
jointly optimizing RB allocation, MCS level selection, and transmit power control across clients.
By doing so, per-round communication latency under time-varying and frequency-selective channels is reduced.
Simulations show that WOS+ consistently surpasses SOTA baselines in both convergence speed and accuracy across diverse system settings. 
These results offer practical guidance for deploying scalable, high-performance FL in heterogeneous, resource-constrained scenarios such as disaster response and autonomous robotics.

\section*{Appendix}

Let $r_t=\mathbb E[F(\bm{w}^t)-F^*]$ and $R_T=\max_{0\le t\le T}r_t$.
For a finite horizon $T$, denote $M_{\mathrm{loc},T}$ as the maximum second moment of the local stochastic gradients over client indices, starting rounds $s<T$, and local iterations $h<H$. 
Since every iterate is obtained from $\bm{w}^0$ through finitely many steps, each applying an $L$-Lipschitz gradient map plus mini-batch noise with bounded second moment, we have $M_{\mathrm{loc},T}<\infty$.
For a client that does not start a local update in round $s$, the corresponding terms are set to zero.
If a local update is terminated early, its local trajectory can be extended to $H$ iterations for analysis only.
These extensions do not affect the algorithm.

We first relate $M_{\mathrm{loc},T}$ to $R_T$. By smoothness of $F$,
\begin{align*}
    \mathbb E\|\nabla F(\bm{w}^s)\|^2\le2Lr_s.
\end{align*}
Assumption 4 therefore gives
$$
\mathbb E\|\nabla f_i(\bm{w}^s)\|^2
\le
2\mathbb E\|\nabla F(\bm{w}^s)\|^2+2\Gamma^2
\le4Lr_s+2\Gamma^2.
$$
Using conditional unbiasedness and the variance bound in Assumption 1, together with $L$-smoothness of $f_i$, we obtain
$$
\mathbb E\|\tilde{\nabla} f_i(\bm{w}_i^{s,h})\|^2
\le
2\mathbb E\|\nabla f_i(\bm{w}^s)\|^2
+
2L^2\mathbb E\|\bm{w}_i^{s,h}-\bm{w}^s\|^2
+\sigma^2.
$$
The local SGD recursion yields
$$
\mathbb E\|\bm{w}_i^{s,h}-\bm{w}^s\|^2
\le
\eta^2h
\sum_{r=0}^{h-1}
\mathbb E\|\tilde{\nabla}f_i(\bm{w}_i^{s,r})\|^2
\le
\eta^2H^2M_{\mathrm{loc},T}.
$$
For randomly initiated local updates, the same estimates follow by including the indicator of the initiation event, which is determined before that update's mini-batches are sampled. Taking the maximum gives
$$
M_{\mathrm{loc},T}
\le
8LR_T+4\Gamma^2+\sigma^2
+
2L^2\eta^2H^2M_{\mathrm{loc},T}.
$$
Since $\eta\le1/(4LH)$, it follows that
\begin{align}\label{eq:mloc bound}
    M_{\mathrm{loc},T}
\le16LR_T+8\Gamma^2+2\sigma^2.
\end{align}

Next, we bound the discrepancy between the aggregated update and the current global gradient. 
For a local update originating from round $s$, write
\begin{align}
\bm{g}_i^s=H\nabla f_i(\bm{w}^s)+\bm{\omega}_i^s+\bm{\zeta}_i^s,
\end{align}
where
\begin{align}\label{eq:omega}
    \bm{\omega}_i^s
=
\sum_{h=0}^{H-1}
\left[
\nabla f_i(\bm{w}_i^{s,h})-\nabla f_i(\bm{w}^s)
\right]
\end{align}
and
\begin{align}\label{eq:zeta}
    \bm{\zeta}_i^s=\sum_{h=0}^{H-1}
\left[
\nabla\widetilde f_i(\bm{w}_i^{s,h})
-\nabla f_i(\bm{w}_i^{s,h})
\right].
\end{align}
Define
$$
\bm{b}^t
=
\sum_{i\in \mathcal S^t}\beta_i^t\nabla f_i(\bm{w}^t)
-\nabla F(\bm{w}^t),
$$
$$
\bar{\bm{\Delta}}^t
=
\sum_{i\in \mathcal S^t}\beta_i^t
\left[
\nabla f_i(\bm{w}^{s(i)})-\nabla f_i(\bm{w}^t)
\right],
$$
$$
\bar{\bm{\omega}}^t=\sum_{i\in \mathcal S^t}\beta_i^t\bm{\omega}_i^{s(i)},
\qquad
\bar{\bm{\zeta}}^t=\sum_{i\in \mathcal S^t}\beta_i^t\bm{\zeta}_i^{s(i)}.
$$
Then
\begin{align}
    \bar{\bm{g}}^t&=H\nabla F(\bm{w}^t)+\bm{e}^t+\bar{\bm{\zeta}}^t,\label{eq:g bar}\\
    \bm{e}^t&=H\bm{b}^t+H\bar{\bm{\Delta}}^t+\bar{\bm{\omega}}^t\label{eq:error}.
\end{align}

Under Assumption 2, an update aggregated in round $t$ originates from one of at most $\Theta^0+1$ starting rounds. Hence there are at most $\mathcal K=N(\Theta^0+1)$ possible client–starting-round pairs. Applying Jensen's inequality before taking expectations and bounding the selected terms by the sum over these possible pairs gives
\begin{align}\label{eq:g bar bound}
    \mathbb E\|\bar{\bm{g}}^t\|^2\le\mathcal K H^2M_{\mathrm{loc},T}.
\end{align}

For the staleness term, the global update recursion implies
$$
\bm{w}^t-\bm{w}^{s(i)}
=
-\eta\sum_{o=s(i)}^{t-1}\bar{\bm{g}}^o.
$$
Since $t-s(i)\le\Theta^t$, smoothness and Jensen's inequality give
$$
\|\bar{\bm{\Delta}}^t\|^2
\le
L^2\eta^2\Theta^t
\sum_{o=\max\{0,t-\Theta^t\}}^{t-1}
\|\bar{\bm{g}}^o\|^2.
$$
Therefore,
\begin{align}\label{eq:delta bound}
    \mathbb E\|\bar{\bm{\Delta}}^t\|^2\le\mathcal K L^2\eta^2H^2(\Theta^t)^2M_{\mathrm{loc},T}.
\end{align}

For a local update, smoothness, Minkowski's inequality, and local deviation bound yield
$$
\mathbb E\|\bm{\omega}_i^s\|^2
\le
L^2\eta^2
\left(\sum_{h=0}^{H-1}h\right)^2
M_{\mathrm{loc},T}
=
L^2\eta^2J^2M_{\mathrm{loc},T}.
$$
The martingale-difference property in Assumption 1 also gives
$$
\mathbb E\|\bm{\zeta}_i^s\|^2\le H\sigma^2.
$$
Using the same bound over possible contributing pairs,
\begin{align}\label{eq:omega zeta bound}
\begin{aligned}
    &\mathbb E\|\bar{\bm{\omega}}^t\|^2
\le
\mathcal K L^2\eta^2J^2M_{\mathrm{loc},T},\\
&\mathbb E\|\bar{\bm{\zeta}}^t\|^2
\le\mathcal K H\sigma^2.
\end{aligned}
\end{align}
Moreover, $\bar{\bm\zeta}^t$ is uncorrelated with $\nabla F(\bm w^t)$.
For each $i\in\mathcal S^t$, the local update aggregated in round $t$ has not been incorporated into $\bm w^t$, since a client does not start a new local update before completing its current one.
In addition, $\mathcal S^t$ and $\beta_i^t$ are determined by computation times and channel realizations, which are independent of the mini-batch sampling (Assumption~1).
Hence, conditioned on $\bm w^t$, the client selection, and $\bm w_i^{s(i),h}$, each noise term $\tilde\nabla f_i(\bm w_i^{s(i),h})-\nabla f_i(\bm w_i^{s(i),h})$ has zero mean, which yields
\begin{equation}
\mathbb E\langle\nabla F(\bm w^t),\bar{\bm\zeta}^t\rangle=0. \label{eq:zeta_orth}
\end{equation}

Moreover, Assumption 4 and the normalized nonnegative weights imply
$$
\|\bm{b}^t\|^2
\le
\sum_{i\in \mathcal{S}^t}\beta_i^t
\|\nabla f_i(\bm{w}^t)-\nabla F(\bm{w}^t)\|^2
\le\Gamma^2.
$$
Consequently, 
\begin{align}\label{eq:error bound}
\mathbb E\|\bm{e}^t\|^2
&\le
3H^2\mathbb E\|\bm{b}^t\|^2
+3H^2\mathbb E\|\bar{\bm{\Delta}}^t\|^2
+3\mathbb E\|\bar{\bm{\omega}}^t\|^2\notag\\
&\le 3H^2\Gamma^2+A_tM_{\mathrm{loc},T}.
\end{align}

By the smoothness of $F$ and the global update,
\begin{align*}
\mathbb E[F(\bm{w}^{t+1})]
&\le
\mathbb E[F(\bm{w}^t)]
-\eta H\mathbb E\|\nabla F(\bm{w}^t)\|^2\\
&\quad
-\eta\mathbb E\langle\nabla F(\bm{w}^t),\bm{e}^t\rangle
+\frac{L\eta^2}{2}
\mathbb E\|\bar{\bm{g}}^t\|^2.
\end{align*}
Expanding the squared norm and using $\mathbb E\langle\nabla F(\bm{w}^t),\bar{\bm{\zeta}}^t\rangle=0$ gives
\begin{align*}
    \mathbb E\|\bar{\bm{g}}^t\|^2 &\le 2H^2\mathbb E\|\nabla F(\bm{w}^t)\|^2 +3\mathbb E\|\bm{e}^t\|^2 +2\mathbb E\|\bar{\bm{\zeta}}^t\|^2.
\end{align*}
Here, the remaining cross terms are bounded using
$$
2H\langle\nabla F(\bm{w}^t),\bm{e}^t\rangle
\le
H^2\|\nabla F(\bm{w}^t)\|^2
+\|\bm{e}^t\|^2
$$
and
$$
2\langle \bm{e}^t,\bar{\bm{\zeta}}^t\rangle \le\|\bm{e}^t\|^2+\|\bar{\bm{\zeta}}^t\|^2.
$$
Also,
$$
-\eta\langle\nabla F(\bm{w}^t),\bm{e}^t\rangle
\le
\frac{\eta H}{2}\|\nabla F(\bm{w}^t)\|^2
+
\frac{\eta}{2H}\|\bm{e}^t\|^2.
$$
Combining these inequalities with $\eta\le1/(4LH)$, $c=\frac{\eta}{2H}+2L\eta^2$ gives
\begin{align}\label{eq:recursive}
    &\mathbb E[F(\bm{w}^{t+1})]
\le
\mathbb E[F(\bm{w}^t)]
-\frac{\eta H}{4}\mathbb E\|\nabla F(\bm{w}^t)\|^2\notag\\
&\quad+c\mathbb E\|\bm{e}^t\|^2+2L\eta^2\mathcal{K}H\sigma^2.
\end{align}
The last two terms in \eqref{eq:recursive} are bounded by $c(B_0+A_tM_{\mathrm{loc},T})$ using \eqref{eq:error bound}.

Strong convexity implies
$$
\|\nabla F(\bm{w}^t)\|^2
\ge2\mu\left[F(\bm{w}^t)-F^*\right].
$$
Hence, for $t<T$,
\begin{align}\label{eq:r_t+1}
    r_{t+1}
\le
\rho r_t+c\left(B_0+A_tM_{\mathrm{loc},T}\right).
\end{align}
Iterating this inequality and using $A_t\le A_{\max}$ yields
\begin{align}\label{eq:R_t}
    R_T
\le
r_0+
\frac{c}{1-\rho}
\left(B_0+A_{\max}M_{\mathrm{loc},T}\right).
\end{align}
Combining \eqref{eq:mloc bound} and \eqref{eq:R_t}, we obtain
\begin{align}\label{eq:mloc bound 2}
    M_{\mathrm{loc},T}
\le
16L\left(r_0+\frac{cB_0}{1-\rho}\right)
+8\Gamma^2+2\sigma^2
+\chi M_{\mathrm{loc},T}.
\end{align}
Since $\chi<1$, rearranging gives the uniform bound
\begin{align}\label{eq:mloc bound 3}
    M_{\mathrm{loc},T}\le\mathcal M.
\end{align}
In particular, \eqref{eq:g bar bound} implies
\begin{align*}
    \mathbb E\|\bar{\bm{g}}^t\|^2
\le\mathcal K H^2\mathcal M,
\end{align*}
independently of the training horizon. 
Substituting \eqref{eq:mloc bound 3} into \eqref{eq:r_t+1} and iterating finally gives
\begin{align*}
    r_T
\le
\rho^T r_0+
c\sum_{t=0}^{T-1}\rho^{T-1-t}
\left(B_0+A_t\mathcal M\right),
\end{align*}
which proves Lemma 1.

\bibliographystyle{IEEEtran}
\bibliography{ref}

\begin{IEEEbiography}
[{\includegraphics[
    width=1in,
    height=1.25in,
    clip,
    keepaspectratio
]{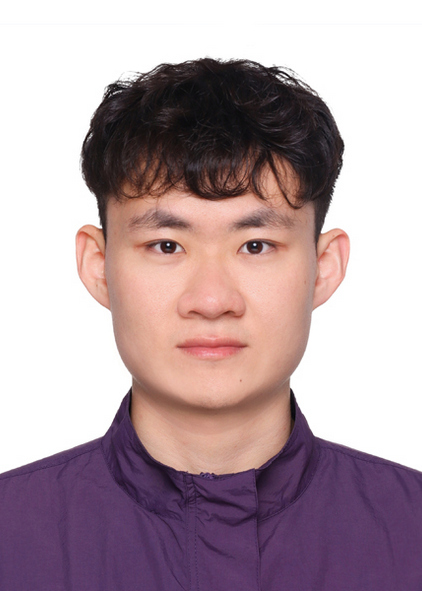}}]
{Fangtong Zhou} (Graduate Student Member, IEEE) received the B.E. degree in information engineering from the South China University of Technology, Guangzhou, China, in 2021, and the M.S. degree in information and communication engineering from ShanghaiTech University, Shanghai, China, in 2024. 
He is currently pursuing Ph.D. degree in the Bradley Department of Electrical and Computer Engineering at Virginia Tech, Blacksburg, VA, USA. 
His research interests include federated learning and agentic AI.
\end{IEEEbiography}

\begin{IEEEbiography}
[{\includegraphics[
    width=1in,
    height=1.25in,
    clip,
    keepaspectratio
]{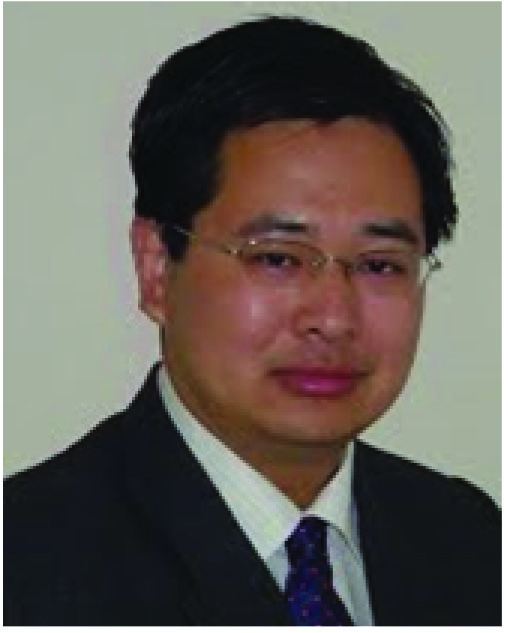}}]
{Yi Shi} (Fellow, IEEE) is a Research Associate Professor at Commonwealth Cyber Initiative, Virginia Tech, Arlington, VA, USA. 
He is also a Research Associate Professor in the Bradley Department of Electrical and Computer Engineering (by courtesy) at Virginia Tech, Blacksburg, VA, USA. 
Dr. Shi's research focuses on algorithm design, optimization, and machine learning for NextG wireless networks. 
His work has appeared in top-tier IEEE/ACM journals and international conferences. 
He was a recipient of a number of best paper awards, including the 
2023 IEEE INFOCOM Test of Time Paper Award. 
He was an Exemplary Editor for IEEE Transactions on Cognitive Communications and Networking and an Exemplary Editor for IEEE Communications Surveys and Tutorials in 2014. 
Dr. Shi is an IEEE VTS Distinguished Lecturer.
He also served as a TPC chair for a number of IEEE and ACM symposiums, tracks, and workshops and a chair for IEEE INFOCOM 2026 and 2027 Workshops.
\end{IEEEbiography}

\begin{IEEEbiography}
[{\includegraphics[
    width=1in,
    height=1.25in,
    clip,
    keepaspectratio
]{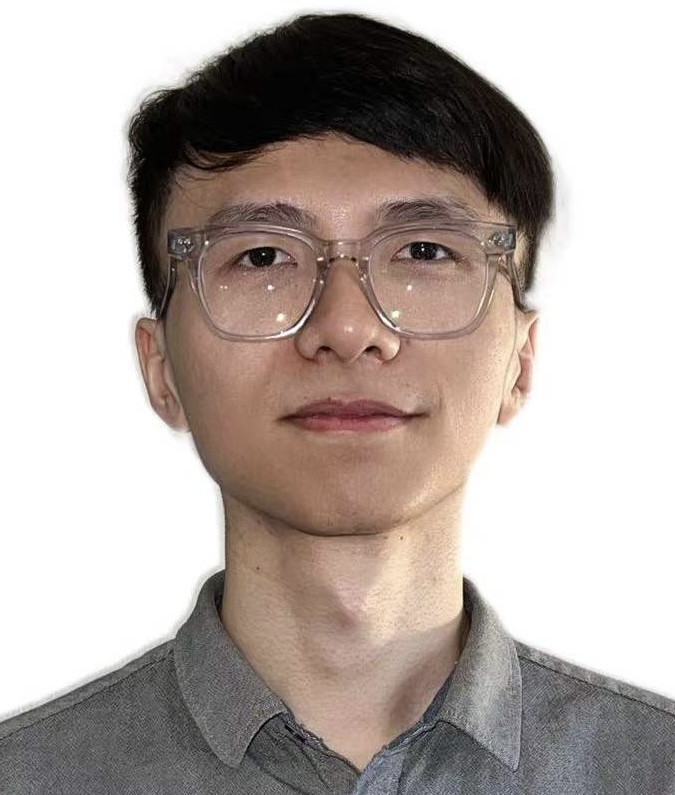}}]
{Yubo Wu} (Member, IEEE) received the B.E. and M.S. degrees in telecommunications engineering from Beijing University of Posts and Telecommunications (BUPT), Beijing, China, in 2016 and 2019, respectively, and the Ph.D. degree in electrical engineering from the Bradley Department of Electrical and Computer Engineering, Virginia Tech, Blacksburg, VA, USA, in 2026.
His research interests include automotive radar signal processing, wireless networking, and novel GPU-based design and implementation to accelerate computation for real-time applications.
\end{IEEEbiography}

\begin{IEEEbiography}
[{\includegraphics[
    width=1in,
    height=1.25in,
    clip,
    keepaspectratio
]{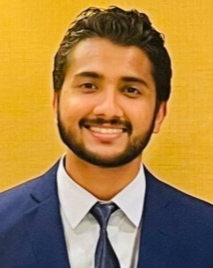}}]
{Shiva Acharya} (Graduate Student Member, IEEE) is a Ph.D. student in the Bradley Department of Electrical and Computer Engineering at Virginia Tech, Blacksburg, Virginia, USA. 
He earned his M.S. degree in Computer Engineering from Virginia Tech in 2023 and his B.S. degree in Electrical Engineering from McNeese State University in Lake Charles, Louisiana, in 2020.
His current research interests include wireless network optimization, managing channel uncertainty in wireless networks, stochastic optimization, real-time algorithm design, spectrum sharing, and machine learning.

\end{IEEEbiography}

\begin{IEEEbiography}
[{\includegraphics[trim={1cm 0cm 1cm 0cm},width=1in,height=1.25in,clip,keepaspectratio]{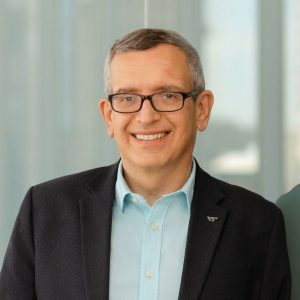}}]
{Luiz DaSilva} (Fellow, IEEE) is the inaugural executive director of the Commonwealth Cyber Initiative (CCI), an organization bringing together 46 institutions of higher education in Virginia, USA, with a common mission of research, innovation, and workforce development in cybersecurity. He is also the Bradley Professor of Cybersecurity in the Department of Electrical and Computer Engineering at Virginia Tech. Prior to that, he was the telecommunications chair holder at Trinity College in Dublin, Ireland, and director of CONNECT---the Science Foundation Ireland Centre for Future Communications and Networks. He is a Fellow of the IEEE for his contributions to cognitive networking and to resource management in wireless networks. He pioneered the application of game theory to analyze and design wireless networks, authoring the first book on the topic. He has also been an IEEE Communications Society Distinguished Lecturer, a Fellow of Trinity College Dublin, and a Virginia Tech College of Engineering Faculty Fellow.
\end{IEEEbiography}

\begin{IEEEbiography}
[{\includegraphics[
    width=1in,
    height=1.25in,
    clip,
    keepaspectratio
]{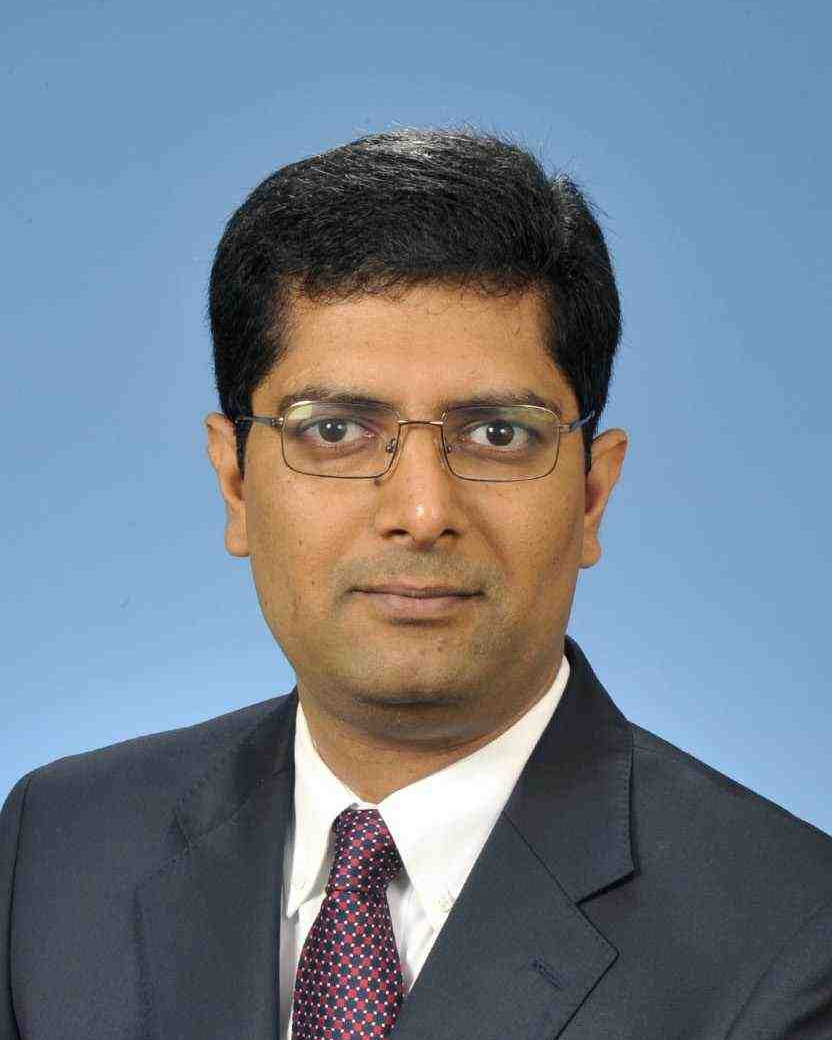}}]
{Sastry Kompella} (Fellow, IEEE) received the Ph.D. degree in computer engineering from Virginia Tech in 2006. He is the Co-Founder, and CEO of Nexcepta, Inc., where he leads research and development in advanced wireless communications, networking, spectrum operations, and artificial intelligence. Previously, he served as Head of the Wireless Networks Research Section at the U.S. Naval Research Laboratory. He has authored or coauthored more than 220 peer-reviewed publications, including seven award-winning papers, as well as a patent, a book, and five book chapters. His research interests include AI/ML for RF, dynamic spectrum access, integrated sensing and communications, 5G/NextG systems, network optimization, and age of information. Dr. Kompella is an Associate Editor of the IEEE/ACM Transactions on Networking and has held numerous leadership roles within IEEE conferences and technical activities.

\end{IEEEbiography}

\begin{IEEEbiography}
[{\includegraphics[
    width=1in,
    height=1.25in,
    clip,
    keepaspectratio
]{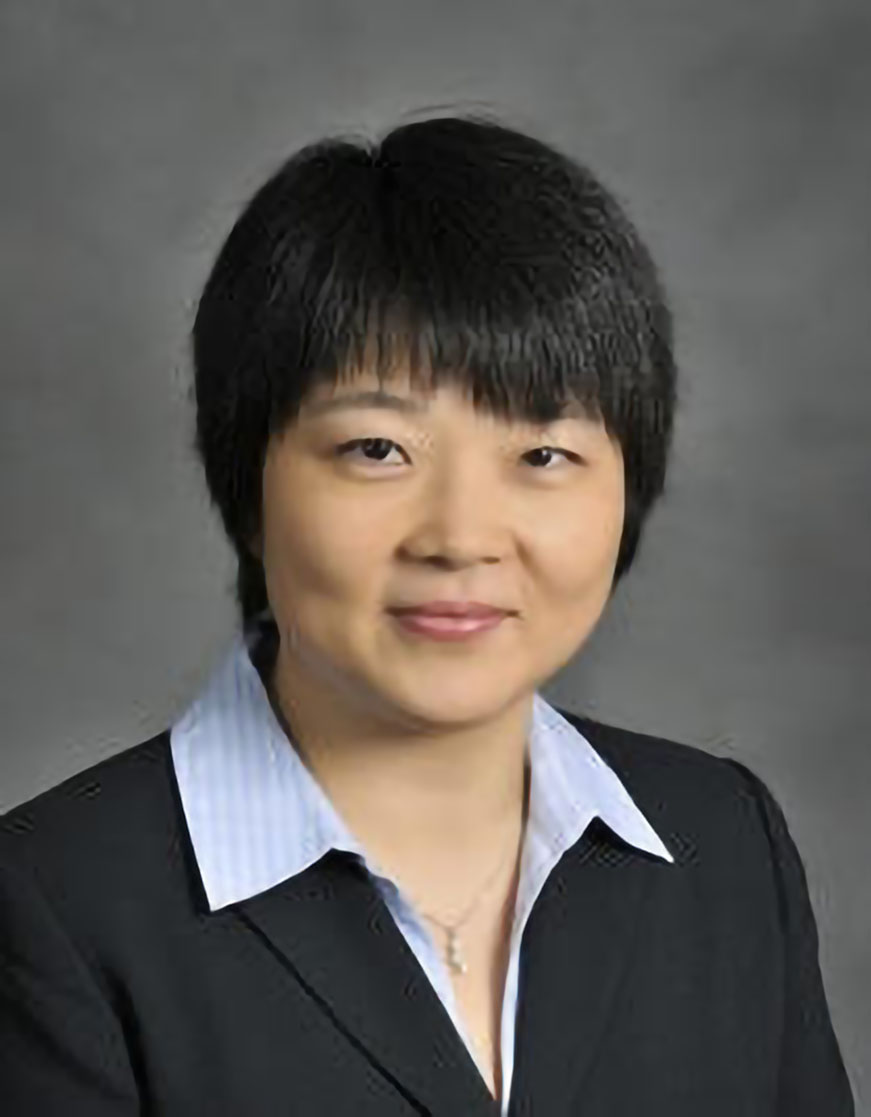}}]
{Wenjing Lou} (Fellow, IEEE) is the W.C. English Endowed Professor of Computer Science at Virginia Tech, USA, and a Fellow of both IEEE and ACM. Her research spans multiple areas in cybersecurity, including wireless network security, trustworthy AI, blockchain, and security and privacy in IoT systems. She is a Highly Cited Researcher recognized by Clarivate’s Web of Science Group.
She received the Virginia Tech Alumni Award for Research Excellence in 2018. She was the recipient of the IEEE INFOCOM Test of Time Paper Award in 2020 and the IEEE INFOCOM Achievement Award in 2025. She served as TPC Chair for IEEE INFOCOM 2019 and ACM WiSec 2020, and as Steering Committee Chair of the IEEE CNS conference from 2013 to 2020. She has been the Chair of the IEEE INFOCOM Steering Committee since 2026. From 2014 to 2017, she served as a Program Director at the U.S. National Science Foundation. 
\end{IEEEbiography}

\begin{IEEEbiography}
[{\includegraphics[
    width=1in,
    height=1.25in,
    clip,
    keepaspectratio
]{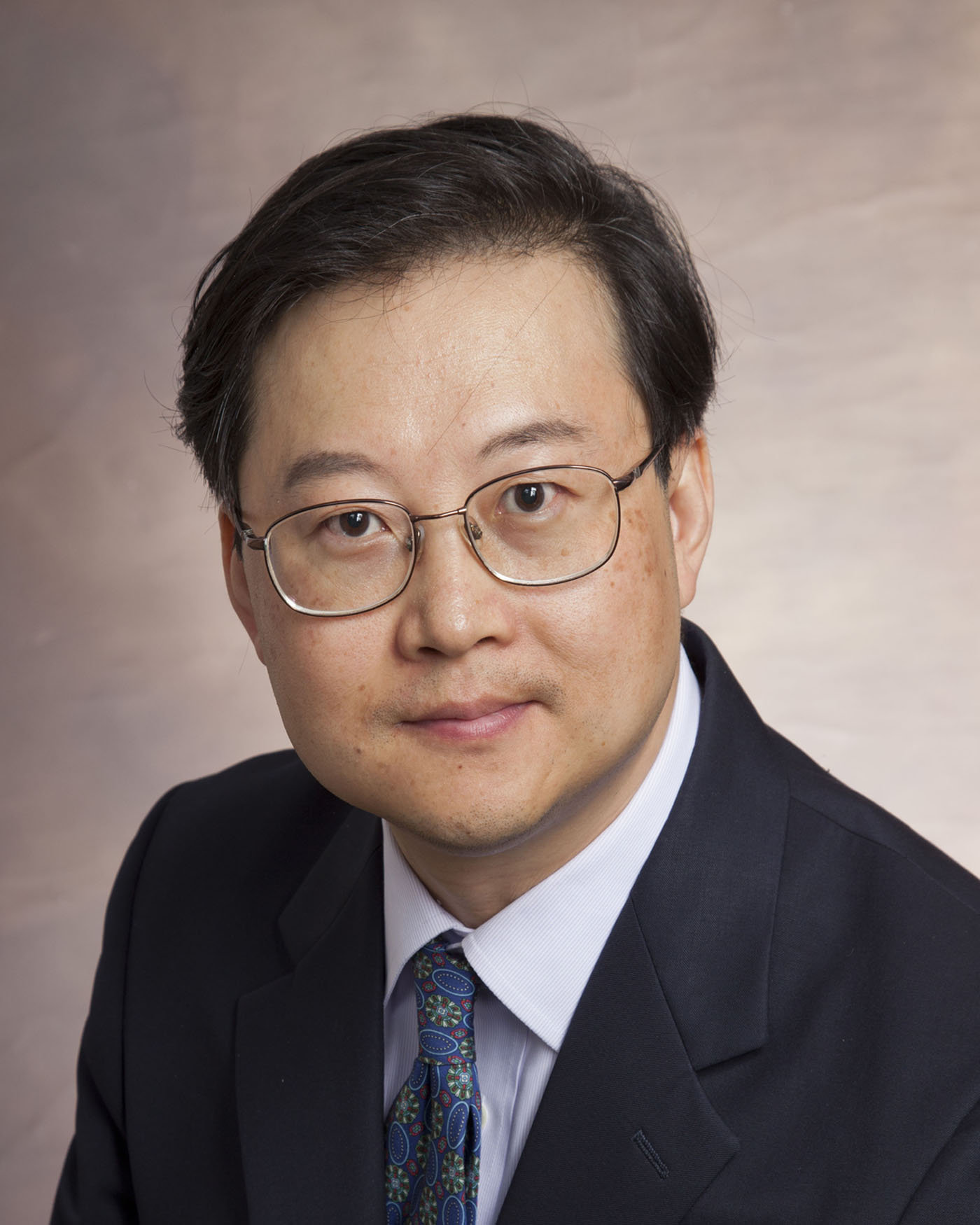}}]
{Y. Thomas Hou} (Fellow, IEEE) received his Ph.D. from NYU Tandon School of Engineering in 1998. He is currently Bradley Distinguished Professor of Electrical and Computer Engineering at Virginia Tech, Blacksburg, VA, USA, which he joined in 2002. He was a Member of Research Staff at Fujitsu Laboratories of America in Sunnyvale, CA from 1997 to 2002. 
His current research focuses on developing real-time optimal solutions to complex science and engineering problems arising from wireless and mobile networks. 
He is also interested in wireless security.  
He authored/co-authored two textbooks and has published over 400 papers in IEEE/ACM journals and conferences. 
His papers were recognized by 12 best paper awards from IEEE and ACM, including an IEEE INFOCOM Test of Time Paper Award in 2023. 
He holds six U.S. patents.  
Prof. Hou was named an IEEE Fellow for contributions to modeling and optimization of wireless networks.  
He was/is on the editorial boards of a number of IEEE and ACM transactions and journals. 
He was Steering Committee Chair of IEEE INFOCOM conference and was a member of the IEEE Communications Society Board of Governors.  He was also a Distinguished Lecturer of the IEEE Communications Society.
\end{IEEEbiography}
\end{document}